\PassOptionsToPackage{dvipsnames}{xcolor}
\documentclass[aps,prx,reprint,superscriptaddress,groupedaddress,floatfix]{revtex4-2}

\usepackage[T1]{fontenc}
\usepackage{amsmath,amssymb,amsthm,mathtools}
\usepackage{graphicx}
\usepackage{tikz}
\usetikzlibrary{arrows.meta,backgrounds,calc,fit,positioning,shapes.geometric}
\usepackage[dvipsnames]{xcolor}
\usepackage{hyperref}
\hypersetup{colorlinks=true,citecolor=NavyBlue,linkcolor=BrickRed,urlcolor=Blue}
\usepackage{placeins}
\usepackage{booktabs}
\usepackage{multirow}
\usepackage{enumitem}
\setlist{nosep,leftmargin=*}

\newtheorem{theorem}{Theorem}
\newtheorem{proposition}{Proposition}

\newtheorem{definition}{Definition}

\theoremstyle{remark}

\newcommand{\1}{\mathbf{1}}
\newcommand{\R}{\mathbb{R}}
\newcommand{\cP}{\mathcal{P}}
\newcommand{\cN}{\mathcal{N}}
\newcommand{\cB}{\mathcal{B}}

\tikzset{
  concept/.style={draw,rounded corners=2pt,thick,align=center,
    minimum height=8mm,inner xsep=5pt,fill=white},
  smallconcept/.style={draw,rounded corners=2pt,align=center,
    minimum height=6.5mm,inner xsep=3pt,fill=white},
  posetnode/.style={circle,draw,thick,minimum size=5.5mm,inner sep=0pt,fill=white},
  liftprincipal/.style={circle,draw,thick,minimum size=7mm,inner sep=1pt,
    fill=Goldenrod!28},
  liftother/.style={circle,draw,minimum size=7mm,inner sep=1pt,fill=white},
  flow/.style={-{Latex[length=2.2mm]},thick},
  faint/.style={draw=black!25,text=black!45}
}
\usepackage[capitalise,noabbrev]{cleveref}

\begin{document}

\title{A theory of higher-order interactions through mereological refinement}

\author{Abel Jansma}
\affiliation{Dutch Institute for Emergent Phenomena, Netherlands}
\affiliation{Institute of Physics, University of Amsterdam, Netherlands}
\affiliation{Institute for Logic, Language and Computation, University of Amsterdam, Netherlands}
\affiliation{XOR Labs, London, UK}

\author{Fernando E. Rosas}
\affiliation{Centre for Eudaimonia and Human Flourishing, University of Oxford, Oxford, UK}
\affiliation{Department of Informatics, University of Sussex, Brighton, UK}
\affiliation{Department of Brain Sciences and Centre for Complexity Science, Imperial College London, London, UK}
\affiliation{XOR Labs, London, UK}


\begin{abstract}
\noindent
Higher-order interactions offer a powerful framework for investigating how parts of a system come together to give rise to collective phenomena. 
Unfortunately, there is a lack of general principles for determining which interactions to investigate and at what resolution they should be described. 
Here we address these questions by developing \emph{mereological refinement}, a formalism that explains how higher-order interactions arise and how their resolution can be tuned. 
Our central insight is that higher-order descriptions can be systematically constructed by promoting predicates about existing parts to parts in their own right. 
Remarkably, despite a combinatorial explosion, results show that a refined set of higher-order interactions can remain computationally tractable for non-negative monotone observables. 
Moreover, empirical analyses show that mereological refinement yields sparser descriptions of Boolean functions, and enables an exact decomposition of information about antibody binding affinity across sixteen mutations. 
When applied to partitions instead of subsets, the same construction recovers a hierarchy of quantum separability descriptions and a measure of genuine multipartite entanglement, and led to a counterexample to the conjectured monotonicity of the multi-entropy under refinement. 
Taken together, these results demonstrate how descriptions of collective phenomena depend on the language used to describe them, and provide a systematic approach to adapt that language to the scientific question under investigation.

\vspace{0.2cm}
\noindent
\textbf{Significance statement.} 
What makes an interaction `higher-order'? 
Scientists often ask which parts of a system act together to achieve an outcome. 
However, knowing how many components are engaged in an interaction leaves open \emph{how} they participate in it. 
We develop a mathematical framework that systematically distinguishes different types of participation, which explains how the choice of description shapes the interactions we look for. 
Surprisingly, enriching a description can make collective behaviour simpler to explain and easier to analyse. 
Applications to information processing, antibody binding, and quantum entanglement demonstrate how researchers can adjust the resolution of their analyses to the scientific questions they wish to answer.
\end{abstract}

\maketitle

\section{Introduction}
The study of higher-order interactions has led to new insights regarding physical systems~\cite{battiston2020networks,santoro2023higher}, genetic organisation~\cite{cang2020inferring,park2021higher,jansma2025high} and both biological~\cite{gatica2021high,luppi2022synergistic,herzog2022genuine,varley2023information,varley2023multivariate} and artificial~\cite{tax2017partial,proca2022synergistic,kaplanis2023learning,jansma2026compositional} neural systems. 
Across these fields, higher-order interactions are commonly understood as effects involving several components in ways that cannot be reduced~\cite{battiston2021physics}. 
Despite the success of these approaches, a fundamental question remains: 
what determines which higher-order interactions we look for, and how can we control the resolution at which they are described?

Consider three genes contributing to a phenotype: all three may be jointly required, any two may suffice, or one may substitute for the other two. 
These possibilities involve the same number of components, yet they express fundamentally different forms of collective organisation. 
Thus, determining how many components engage in an interaction leaves open \emph{how} they participate, and distinguishing these possibilities requires a language in which collective effects can be distinctly expressed.

A common strategy for characterising collective effects is to compare an observable across different subsets of components and isolate contributions that cannot be attributed to smaller subsets.
Examples include coalition-based approaches in game theory~\cite{shapley1953value,harsanyi1959bargaining}, cluster expansions in statistical physics~\cite{wortis1974linked,rigol2006numerical}, and epistatic effects in genetics \cite{beerenwinkel2007epistasis}. 
These approaches rest on a crucial assumption: that subsets are the appropriate lens through which to study collectives. 
Subsets constitute one possible \emph{mereology}---i.e., a specification of what counts as a part of a system and how parts relate to one another. 

Other scientific questions have motivated the usage of different mereologies. 
For instance, work in quantum mechanics has used \emph{partitions} to characterise alternative factorisations of multipartite states~\cite{zanardi2004tensor,carroll2021quantum}, and advances in partial information decomposition have used \emph{antichains} of subsets to characterise alternative ways of accessing information~\cite{williams2010nonnegative,gutknecht2021bits,rauh2017secret,rosas2015understanding,griffith2014quantifying}. 
Previous work has shown that these approaches share a common formal scaffolding rooted in Möbius inversion~\cite{jansma2024mereological}. 
This raises the question of how such mereologies can be systematically constructed and related to one another.

Here we introduce a theory of \emph{mereological refinement}, which addresses these questions while providing a principled explanation for where higher-order effects come from and how we can tune them. 
Our central insight is that higher-order descriptions arise by promoting predicates about existing parts to parts in their own right. 
We formalise this idea through complementary constructions that introduce conjunctions and disjunctions of parts, while preserving the original
mereology. 
Iterating these constructions generates a hierarchy of increasingly expressive descriptions of the same system, allowing the resolution of interactions to be adjusted to the task at hand.

Our results also demonstrate how a richer language can yield a simpler description. 
We prove that, for a broad class of observables, the refined decomposition is sparse and can be computed exactly by sorting the original measurements.
Moreover, we show how refinement can resolve otherwise cancelling contributions and reduce the number of active interactions in Boolean functions. 
Our framework also enables an exact partial information decomposition~\cite{williams2010nonnegative} across
sixteen mutations affecting antibody binding affinity and, when applied to partitions instead of subsets, recovers a hierarchy of quantum separability descriptions. 
The framework also led to a counterexample that disproves a recent conjecture~\cite{gadde2024monotonicity} regarding the monotonicity of the multi-entropy---a promising measure of entanglement~\cite{gadde2022new}. 
Together, these results show how the choice of a language of parts shapes higher-order structures, and how this can be systematically refined to address different scientific questions---turning the language in which we describe collective behaviour into an object of scientific investigation in its own right.

\section{How to build higher-order descriptions}

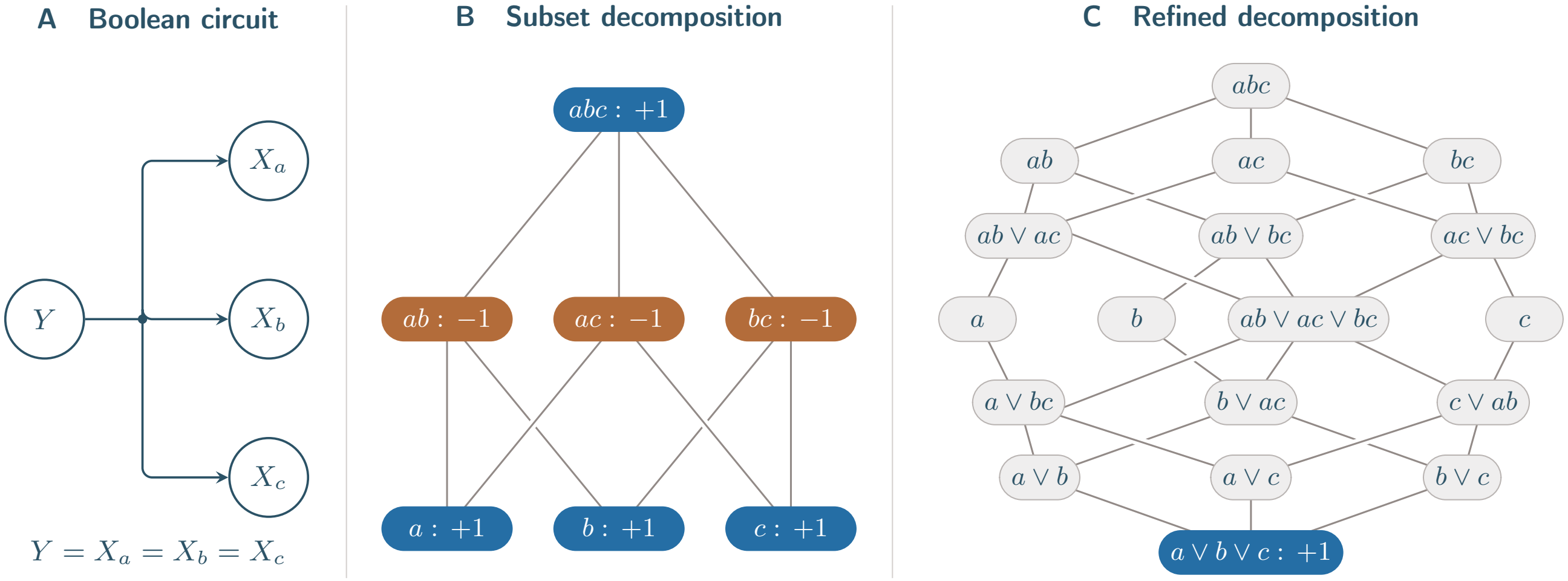
\begin{figure*}[t]
\centering
\colorlet{tcInk}{MidnightBlue!48!black}
\colorlet{tcPlus}{RoyalBlue!78!black}
\colorlet{tcMinus}{BurntOrange!62!BrickRed}
\colorlet{tcMinus}{tcMinus!76!black}
\colorlet{tcLine}{Gray!92!Brown}
\colorlet{tcPaper}{Apricot!5!white}
\colorlet{tcGold}{Goldenrod!55!BurntOrange}
\pgfdeclarelayer{tcLinks}
\pgfsetlayers{tcLinks,main}
\begin{tikzpicture}[text=tcInk,font=\small,
 tcWire/.style={draw=tcInk,line width=.69pt,rounded corners=3pt},
 tcEdge/.style={draw=tcLine,line width=.57pt},
 tcOver/.style={tcEdge,preaction={draw=white,line width=2.7pt}},
 tcCell/.style={scale=.92,rounded corners=7pt,minimum height=5.3mm,minimum width=9.2mm,
    inner xsep=4pt,inner ysep=1pt,outer sep=0pt,text height=1.65ex,text depth=.32ex},
 tcPos/.style={tcCell,fill=tcPlus,text=white,minimum width=15.6mm},
 tcNeg/.style={tcCell,fill=tcMinus,text=white,minimum width=15.6mm},
 tcZero/.style={tcCell,fill=tcLine!12,draw=tcLine!62,line width=.38pt},
 tcTitle/.style={font=\sffamily\bfseries\small}]
\foreach \x in {3.78,9.75} \draw[tcLine!35,line width=.4pt] (\x,-.1)--(\x,6.16);
\node[tcTitle] at (1.72,6.02) {A\quad Boolean circuit};
\node[tcTitle] at (6.76,6.02) {B\quad Subset decomposition};
\node[tcTitle] at (13.67,6.02) {C\quad Refined decomposition};
\node[circle,draw=tcInk,line width=.7pt,minimum size=8.6mm] (bit) at (.48,2.73) {$Y$};
\draw[tcWire] (bit)--(1.55,2.73);
\foreach \i/\y in {a/4.46,b/2.73,c/1}{
 \node[circle,draw=tcInk,line width=.7pt,minimum size=8.6mm] (x\i) at (2.93,\y) {$X_{\i}$};
 \draw[tcWire,->,>=stealth] (1.55,2.73) |- (x\i.west);
}
\fill[tcInk] (1.55,2.73) circle (1.45pt);
\node at (1.72,.18) {$Y=X_a=X_b=X_c$};
\begin{scope}[xshift=6.76cm]
\node[tcPos] (top) at (0,5.02) {$abc:\,+1$};
\foreach \x/\i/\j in {-1.88/a/ab,0/b/ac,1.88/c/bc}{
 \node[tcNeg] (p\j) at (\x,2.73) {$\j:\,-1$};
 \node[tcPos] (s\i) at (\x,.44) {$\i:\,+1$};
 \begin{pgfonlayer}{tcLinks}\draw[tcEdge] (top.center)--(p\j.center);\end{pgfonlayer}
}
\begin{pgfonlayer}{tcLinks}\draw[tcEdge] (sa.center)--(pab.center)--(sb.center)--(pbc.center)--(sc.center);\end{pgfonlayer}
\begin{pgfonlayer}{tcLinks}\draw[tcOver] (sa.center)--(pac.center)--(sc.center);\end{pgfonlayer}
\end{scope}
\begin{scope}[xshift=13.67cm]
\node[tcZero] (t) at (0,5.28) {$abc$};
\node[tcPos] (bot) at (0,.18) {$a\lor b\lor c:\,+1$};
\foreach \x/\j/\k in {-2.31/ab/a\lor b,0/ac/a\lor c,2.31/bc/b\lor c}{
 \node[tcZero] (u\j) at (\x,4.46) {$\j$};
 \node[tcZero] (d\j) at (\x,1) {$\k$};
 \begin{pgfonlayer}{tcLinks}\draw[tcEdge] (t.center)--(u\j.center) (d\j.center)--(bot.center);\end{pgfonlayer}
}
\foreach \x/\i/\j/\k/\l in {-2.54/a/ab/ac/bc,0/b/ab/bc/ac,2.54/c/ac/bc/ab}{
 \node[tcZero] (v\i) at (\x,3.64) {$\j\lor\k$};
 \node[tcZero] (w\i) at (\x,1.82) {$\i\lor\l$};
}
\foreach \rowA/\rowB in {u/v,d/w}{
 \begin{pgfonlayer}{tcLinks}\draw[tcEdge] (\rowB a.center)--(\rowA ab.center)--(\rowB b.center)--(\rowA bc.center)--(\rowB c.center);\end{pgfonlayer}
 \begin{pgfonlayer}{tcLinks}\draw[tcOver] (\rowB a.center)--(\rowA ac.center)--(\rowB c.center);\end{pgfonlayer}
}
\node[tcZero] (m) at (.63,2.73) {$ab\lor ac\lor bc$};
\foreach \x/\i in {-2.99/a,-1.25/b,2.99/c}{
 \node[tcZero] (r\i) at (\x,2.73) {$\i$};
 \begin{pgfonlayer}{tcLinks}\draw[tcEdge] (v\i.center)--(r\i.center)--(w\i.center);\end{pgfonlayer}
}
\begin{pgfonlayer}{tcLinks}\draw[tcEdge] (vb.center)--(m.center)--(wb.center) (vc.center)--(m.center)--(wc.center);\end{pgfonlayer}
\begin{pgfonlayer}{tcLinks}\draw[tcOver] ([xshift=4mm,yshift=.9mm]va.center)--([xshift=-6mm,yshift=1.6mm]m.center) ([xshift=4mm,yshift=-.9mm]wa.center)--([xshift=-6mm,yshift=-1.6mm]m.center);\end{pgfonlayer}
\end{scope}
\end{tikzpicture}%
\caption{\textbf{A richer description can provide a simpler explanation.}
\textbf{(A)} Boolean circuit where one bit is copied into three outputs. We want to describe how the X's can be used to predict $Y$, as captured by the mutual information $I(X_a,X_b,X_c;Y)$. 
\textbf{(B)} On the seven non-empty subsets of X's, the M\"obius inversion assigns $+1$ bit to each singleton, $-1$ to each pair and $+1$ to the triple.
\textbf{(C)} Applying a disjunctive lift over the subset mereology adds eleven parts.
Under the min-extension (Sec.~\ref{sec:min_extension}), only one component ($a\lor b\lor c$) receives a non-zero load---grey nodes have zero coefficient.}
\label{fig:birkhoff-example}
\end{figure*}

\subsection{Mereologies and interactions}

A description of a system must answer two questions: (i) what its parts are, and (ii) how they come together. 

The first question is formally answered by specifying a collection of parts $\cP=\{x,y,\dots\}$ together with a relation $x\leq y$ that determines when a part $x$ is a sub-part of another part $y$. We call such a collection and its partial order a \emph{mereology}.
For simplicity, we assume that mereologies are finite and non-empty. 

The second question is answered by decomposing observables over the mereology, which expresses any measurement in terms of contributions relative to those parts~\cite{rota1964mobius,jansma2024mereological}. Concretely, for a given set of measurements represented by a function $v:\cP\to\R$, one can decompose the value $v(x)$ as
\begin{equation}
  v(x)=\sum_{y\leq x}\partial v(y).
  \label{eq:mobius-intro}
\end{equation}
The term $\partial v(y)$ reflects the contribution of part $y$ after the contributions of smaller parts have been accounted for. The function $\partial v(y)$ is calculated via the \emph{Möbius inversion}, 
which describes incremental changes in functions over ordered sets---corresponding to the `derivative' of $v$ with respect to the mereology (see App.~\ref{app:mereology_examples}).

Importantly, mereologies specify the type of interactions that are being considered. Consider for instance a system made of two parts $a$ and $b$, whose natural mereology contains both parts, their conjunction $ab$, and the empty set $0$. For this mereology, which we call `subset mereology', the term $\partial v(ab)$ accounts for the interaction effect that is not found in $a$ or $b$ on their own. Subset mereologies over more parts 
recapitulate well-known notions of higher-order interactions studied in various disciplines~\cite{amari2001information,battiston2021physics,luppi2024information,marinazzo2024information}, such as triple interactions via terms of the form $\partial v(abc)$  (see Figure~\ref{fig:birkhoff-example}B). For more details, see Ref.~\cite{jansma2024mereological} and \cref{tab:encyclomobius}. 

How does one choose an appropriate mereology? Arguably, the \emph{right} mereology should focus on effective interactions that properly describe a system---as we explain in the following sections.

\subsection{Refining a mereology}

A \emph{mereological refinement} is an embedding of a smaller mereology into a larger one, enriching the ability to describe how parts interact to produce an observed outcome. Here we introduce two systematic refinements of a mereology: a \emph{conjunctive} refinement, which introduces composite parts requiring \emph{all} of a collection of parts, and a \emph{disjunctive} refinement, requiring \emph{any} of them. 

We refer to the operation of taking a mereology and building a refinement as a \emph{Birkhoff lift}~\cite{birkhoff1967lattice}. This construction admits complementary order-theoretic and categorical interpretations, which we introduce next.

\vspace{-0.2cm}
\subsubsection{Order-theoretic interpretation: Up-sets and down-sets}
\label{sec:order_theory}

A mereology specifies which parts are contained in which others, but need not provide a way of combining parts. For example, given two parts $x$ and $y$, there may be no part in $P$ that expresses the joint requirement of $x$ \emph{and} $y$, or the possibility of either $x$ \emph{or} $y$. The Birkhoff lift enriches the mereology by systematically introducing such combinations.

The \emph{conjunctive refinement}, $C(\mathcal{P})$, introduces parts representing joint requirements. Since requiring a part
also entails requiring all its subparts, a collection of requirements can be identified with the set of all parts that they entail. Formally, these are the non-empty \emph{down-sets} of $\mathcal P$: sets $U\subseteq \cP$ such that $x\in U$ and $y\leq x$ imply $y\in U$. Down-sets are naturally ordered by inclusion:
\begin{equation}
    U\leq_{C(\cP)} V
    \quad\Longleftrightarrow\quad
    U\subseteq V.
\end{equation}
In particular, the conjunction of two collections of requirements is simply their union, which corresponds to their least upper bound (or \emph{join}) in $C(P)$.

Similarly, the \emph{disjunctive refinement}, $D(\mathcal P)$, introduces parts representing alternative sufficient conditions. Since any part containing a sufficient part is itself sufficient, a collection of alternatives can be identified
with the set of all parts that suffice. Formally, these are the non-empty \emph{up-sets} of $\mathcal P$: sets $U\subseteq \cP$ such that $x\in U$ and $x\leq y$ imply $y\in U$. Up-sets are naturally ordered by reverse inclusion:
\begin{equation}
    U\leq_{D(\cP)} V
    \quad\Longleftrightarrow\quad
    U\supseteq V.
\end{equation}
The disjunction of two collections of sufficient
conditions is again their union, which now corresponds to their greatest lower bound (or \emph{meet}) in $D(\cP)$.

Down-sets can be labelled by their set of maximal elements $S$, so can be denoted as $\downarrow S$. Similarly, up-sets can be labelled by their minimal elements and can thus be written $\uparrow S$. We may therefore label the elements of $C(\cP)$ (resp. $D(\cP)$) by the maximal (resp. minimal) elements of the down-sets (resp. up-sets). Crucially, one can show that the mereology $\cP$ is embedded in $C(\cP)$ and $D(\cP)$ by considering the down-sets with a single maximal element and the up-sets with a single minimal element.

In contrast, if an up-set has several minimal elements or a down-set several maximal elements, then these form an antichain of alternative minimal/maximal realisations of a genuinely new part. 
Because of this, we represent the components of Birkhoff lifts using antichains (see Figure~\ref{fig:birkhoff-example}C). 

The embedding of $\cP$ into $D(\cP)$ is given by a map $\iota:\cP \hookrightarrow D(\cP)$ that sends $x \mapsto \uparrow \{x\}$. When $\cP$ has nonempty finite meets, one can also define the retraction map $\rho: a \mapsto \bigwedge_{B \in a}B$ that projects refined elements onto the coarse ones. Together, these  form a Galois connection $\iota :\cP \rightleftharpoons D(\cP): \rho$, which can be used to directly express coarse-grained interactions in terms of the finer ones. A similar construction was used in \cite{jansma2024mereological} to derive renormalised Ising interactions. 

From an algebraic perspective, $C(\cP)$ and $D(\cP)$ can be characterised as freely adjoining joins and meets to $\cP$, respectively. The two constructions are dual to one another, satisfying $C(\cP) = D(\cP^*)^*$, where $\cP^*$ is the mereology $\cP$ with its ordering reversed.

\begin{table*}[t]
\centering
\caption{The hierarchy of objects and relationships induced by successive Birkhoff lifts.}
\label{table:categorical}
{\setlength{\tabcolsep}{8pt}
\begin{tabular}{llll}
\hline\hline
Level & Objects & Relationships & Example\\
\hline
\textit{Original mereology} & Parts & Mereological inclusion & $a,b,c$\\
\textit{First refinement} & Predicates about parts & Logical implication & $a\wedge b$\\
\textit{Second refinement} & Predicates about predicates & Higher-order logical implication & $a\vee (b\wedge c)$ \\
\hline\hline
\end{tabular}}
\end{table*}

\subsubsection{Categorical perspective: From parts to predicates}
\label{sec:categorical}

An alternative perspective on the Birkhoff lift comes from category theory, from which a mereology $\mathcal P$ is seen as a category whose objects are parts which have a unique morphism from $x$ to $y$ whenever $x\leq y$~\cite{spivak2014category}. Consider
the category $\mathbf{Bool}$ consisting of two objects $0$ and $1$ ordered by $0\leq 1$. A functor $F:\mathcal P\to\mathbf{Bool}$ is simply a monotone Boolean-valued function; in this context, functors correspond to predicates about parts that respect their mereological ordering.

Interestingly, these predicates themselves naturally form a new category known as the \emph{functor category}, whose objects are functors (i.e., monotone Boolean functions) and whose morphisms are natural transformations between them~\cite{spivak2014category}. In this context, a natural transformation from $F$ to $G$ exists precisely when $F(x)\leq G(x)$ for all $x\in P$. Thus, while the original category describes mereological relationships between parts, the resulting functor category describes logical implications between predicates about those parts.

From this perspective, the Birkhoff lift amounts to switching from parts (objects) to predicates about parts (functors), as summarised in Table~\ref{table:categorical}. Crucially, every part can itself be characterised by a predicate specifying which other parts it contains (or, dually, which parts contain it), allowing the original mereology to be recovered within the category of predicates. 
The connection with the order-theoretic interpretation follows by observing that every monotone Boolean function is uniquely characterised by its truth set, which is an up-set of $\mathcal P$ (or a down-set when considering the
reversed ordering)~\cite{gutknecht2021bits}. 
This allows the original mereology to be recovered within the category of predicates, being an instance of the Yoneda embedding~\cite{rosiak2022sheaf,leinster2014basic}. For technical details, see Appendix~\ref{app:categorical}.

In summary, while the order-theoretic perspective explains how refinement enriches the algebraic structure of a mereology, 
the categorical perspective reveals a fundamental interpretation of what it means to move to a higher order of description---making predicates at one level parts at the next. 
In doing this, this latter view builds on a central insight of category theory: that an object can be characterised entirely through its relationships with other objects~\cite{rosiak2022sheaf}.

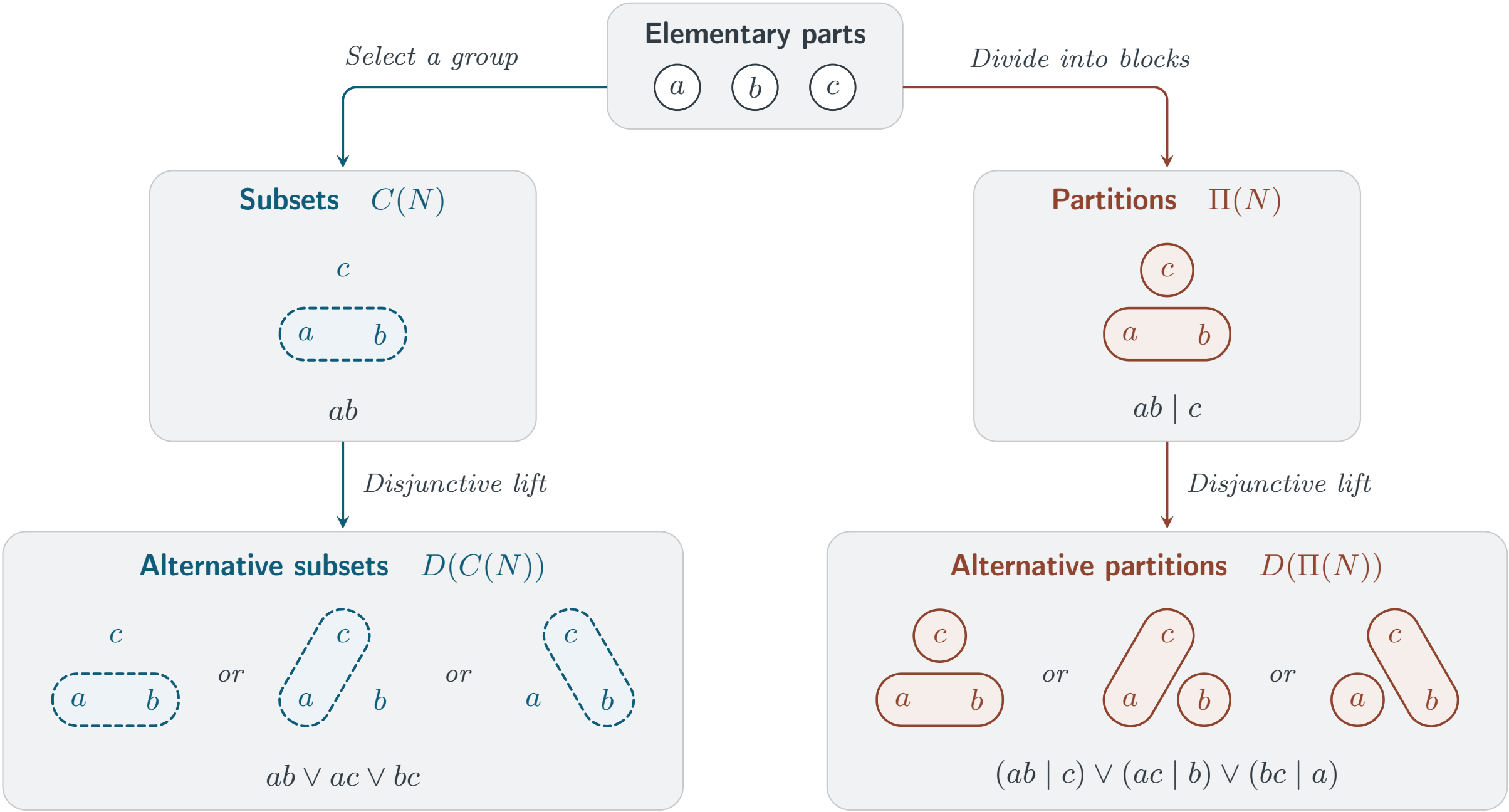
\begin{figure*}[t]
\centering
\colorlet{fhInk}{MidnightBlue!20!Black}
\colorlet{fhTeal}{MidnightBlue!69!Black}
\colorlet{fhRust}{Mahogany!77!Black}
\colorlet{fhLine}{Gray}
\begin{tikzpicture}[text=fhInk,font=\small,>=stealth,
  fhBlock/.style={
  fill=fhLine!11,
  draw=fhLine!48,
  line width=.4pt,
  rounded corners=7pt},
  fhTitle/.style={font=\sffamily\bfseries\small},
  fhDot/.style={circle,minimum size=4.8mm,inner sep=0pt,font=\small},
  fhPath/.style={->,line width=.7pt,rounded corners=4pt},
  fhHint/.style={font=\footnotesize\itshape,fill=white,inner sep=2pt}]
\def\fhGlyph#1#2#3#4{%
\begin{scope}[shift={(#1,#2)}]
  \coordinate (a) at (-.39,-.22517);
  \coordinate (b) at (.39,-.22517);
  \coordinate (c) at (0,.45033);
  \def\fhMode{#3}\def\fhPartition{P}\edef\fhSingle{#4}
  \ifx\fhMode\fhPartition
    \foreach \id/\ang/\first in {c/0/a,b/60/a,a/120/b}{
      \ifx\id\fhSingle
        \begin{scope}[shift={(\first)},rotate=\ang]
          \draw[fhRust,line width=.68pt,fill=fhRust!6,rounded corners=7.5pt]
           (-.275,-.275) rectangle (1.055,.275);
        \end{scope}
        \draw[fhRust,line width=.68pt,fill=fhRust!6] (\id) circle (.275);
      \fi
    }
    \foreach \id in {a,b,c} \node[fhDot,text=fhRust] at (\id) {$\id$};
  \else
    \foreach \id/\ang/\first in {c/0/a,b/60/a,a/120/b}{
      \ifx\id\fhSingle
        \begin{scope}[shift={(\first)},rotate=\ang]
          \draw[fhTeal,line width=.75pt,dash pattern=on 2pt off 1.45pt,
                line cap=round,fill=fhTeal!5,rounded corners=7.5pt]
           (-.275,-.275) rectangle (1.055,.275);
        \end{scope}
      \fi
    }
    \foreach \id in {a,b,c} \node[fhDot,text=fhTeal] at (\id) {$\id$};
  \fi
\end{scope}}
\path[fhBlock] (-1.56,6.87) rectangle (1.56,8.20);
\foreach \x in {-4.35,4.35}{
  \path[fhBlock] (\x-2.04,3.57) rectangle (\x+2.04,6.43);
  \path[fhBlock] (\x-3.59,-.32) rectangle (\x+3.59,2.62);
}
\node[fhTitle] at (0,7.86) {Elementary parts};
\foreach \x/\id in {-.82/a,0/b,.82/c}
 \node[fhDot,draw=fhInk,fill=white,line width=.55pt] at (\x,7.31) {$\id$};
\draw[fhPath,fhTeal] (-1.56,7.31) -| (-4.35,6.46);
\draw[fhPath,fhRust] (1.56,7.31) -| (4.35,6.46);
\node[fhHint] at (-3.42,7.62) {Select a group};
\node[fhHint] at (3.42,7.62) {Divide into blocks};
\foreach \x/\col/\head/\sym in {-4.35/fhTeal/Subsets/C(N),4.35/fhRust/Partitions/\Pi(N)}{
  \node[fhTitle,text=\col] at (\x,6.10) {\head\quad $\sym$};
  \draw[fhPath,\col] (\x,3.57)--(\x,2.65);
  \node[fhHint,anchor=west] at (\x+.12,3.11) {Disjunctive lift};
}
\fhGlyph{-4.35}{4.93}{S}{c}
\fhGlyph{4.35}{4.93}{P}{c}
\node at (-4.35,3.91) {$ab$};
\node at (4.35,3.91) {$ab\mid c$};
\node[fhTitle,text=fhTeal] at (-4.35,2.24) {Alternative subsets\quad $D(C(N))$};
\node[fhTitle,text=fhRust] at (4.35,2.24) {Alternative partitions\quad $D(\Pi(N))$};
\foreach \offset/\id in {-2.40/c,0/b,2.40/a}{
 \fhGlyph{-4.35+\offset}{1.07}{S}{\id}
 \fhGlyph{4.35+\offset}{1.07}{P}{\id}
}
\foreach \x in {-5.55,-3.15,3.15,5.55}
 \node[font=\footnotesize\itshape] at (\x,1.095) {or};
\node at (-4.35,.05) {$ab\lor ac\lor bc$};
\node at (4.35,.05) {$(ab\mid c)\lor(ac\mid b)\lor(bc\mid a)$};
\end{tikzpicture}
\caption{\textbf{One refinement, two kinds of collective structure.}
For $N=\{a,b,c\}$, dashed outlines mark selected subsets (left) and solid outlines enclose each block of a partition (right).
In either case the disjunctive Birkhoff lift turns incomparable alternatives into a single part.
The examples show a target recoverable from any pair of sources but no single source (left)
and biseparability of a pure quantum state (right). Either branch can be refined further.}
\label{fig:hierarchy}
\end{figure*}

\subsection{Sequential refinements and higher-order descriptions}

Let us now consider what happens if one applies refinement successively. 
For this, consider  first a mereology given by $n$ unrelated elementary parts that cannot combine at all, which we call \textit{discrete mereology} and denote by $\cN$. Decomposing observables over this mereology assigns a coefficient to each element of $\cN$ without ascribing any interactions between them. Now, let's refine the discrete mereology. Since the relation $\leq$ contains only equalities in this case, the down-sets of $\cN$ are all possible non-empty subsets of $\cN$, so $C(\cN)$ is the subset mereology, denoted by $\cB_N$. This is the mereology underlying Ising interactions, genetic epistasis, Shapley values, and interaction information (see Appendix~\ref{app:mereology_examples}). 

Interestingly, one can apply refinement again: applying now a disjunctive refinement yields $D(\cB_N)=D(C(\cN))$, which corresponds to the up-sets of the subset mereology. Elements of $D(C(\cN))$ are labelled by the minimal elements of the up-sets, which are all the incomparable subsets of $\cN$. For example, the element labelled by 
$\bigl\{\{1\},\{2,3\}\bigr\}$ corresponds to the change in outcome attributed to ``source 1 alone, or sources 2 and 3 together''. 
For this reason, we also refer to elements of $D(\cP)$ as $\cP$-alternatives, making $D(C(\cN))$ a set of subset-alternatives. Interestingly, this construction of the antichain lattice in two refinement steps combined with the ideas in  Sec.~\ref{sec:order_theory} explains why this lattice contains two logical operations, being isomorphic to the free-distributive lattice (see Ref.~\cite{jansma2025fast}). Two disjunctive lifts in a row yield the mereology $D(D(\cP))$, which introduces two different disjunctive operations and is isomorphic to the algebra of \emph{inquisitive `or'} semantics \cite{roelofsen2013algebraic}.

From the categorical perspective, sequential refinement admits a particularly simple interpretation. While subsets of elementary parts correspond to predicates on those parts, subset-alternatives correspond to
monotone predicates on such predicates (see Table~\ref{table:categorical}). Iterating the construction thus generates a hierarchy of higher-order descriptions, with the objects at each level serving as the domain of predication at the next.

One can in principle continue refining mereologies indefinitely. 
However, this leads to a combinatorial explosion. 
Fortunately, the refined decompositions remain tractable for important classes of observables---as shown in Sec.~\ref{sec:tractability}.

\subsection{Partitions as alternative mereologies}
The first Birkhoff lift of $\cN$ yielded the powerset. However, starting from a set of elements one can also construct the mereology of \emph{partitions} $\Pi(\cN)$, and order these by refinement. Interestingly, the partition lattice is not the Birkhoff lift of a simpler mereology, but it is dual to the powerset lattice through the sub-vs-quotient object duality~\cite{lawvere2003sets,ellerman2010logic}. 

Building on this, one can then construct $D(\Pi(\cN))$ with a standard Birkhoff lift. These two routes for building mereologies, starting from the powerset or partitions,  are illustrated in Fig.~\ref{fig:hierarchy}. Which branch leads to a most useful decomposition is an empirical question, whose answer depends on the physical or statistical nature of the system under study. We illustrate both branches by comparing classical and quantum information decompositions in Sec.~\ref{sec:quantum}.

\section{Taming the combinatorial explosion}
\label{sec:tractability}

While refining a mereology leads to richer analyses, it also raises two practical problems. First, measurements typically exist only on the original parts: an experiment reports a value $v(x)$ for each $x\in \cP$, but says nothing directly about a new element such as ``$a$ \emph{or} $b$''. 
Decomposing over $D(\cP)$ therefore requires a rule for extending $v$ to the refined parts; there are many possible extensions (e.g. interpolation or imputation), but we want a conservative choice that is appropriate for and common in many scientific applications. 
Second, $D(\cP)$ and $C(\cP)$ are typically very large, so even with such a rule the M\"obius inversion of Eq.~\eqref{eq:mobius-intro} often cannot be computed directly. 

This section addresses both problems by introducing a specific extension rule under which many refined coefficients naturally vanish, and the rest can be read off from the sorted original values.

\subsection{The min-extension}
\label{sec:min_extension}
Consider an observable $v: \cP \to \R$ defined over a mereology $\cP$. 
After a disjunctive Birkhoff lift, one needs a way to extend the function domain to $\tilde v: D(\cP) \to \R$. 
An element $x$ of the Birkhoff lift $D(\cP)$ is labelled by a set of incomparable alternatives from $P$. Then $\tilde{v}(x)$ for $x \in D(\cP)$ ought to measure the outcome that can be achieved with \emph{any} of the elements in $x$. 
Thus, it is natural to define the extension of $v$ over $D(\cP)$ as the \emph{minimum} of $v$ on any of the alternatives in $x \in D(\cP)$. The dual max-extension for observables on $C(\cP)$ is outlined in Appendix \ref{app:max-extension}. 

Given a function $v:\cP \to \R$, we define its min-extension $\tilde v : D(\cP) \to \R$ by
\begin{equation}
  \tilde v(x):=\min_{a\in x}v(a),\qquad x\in D(\cP).
  \label{eq:min-extension}
\end{equation}
For elements of $D(\cP)$ with a unique minimal element, this returns the original value, and thus embeds the original function inside the refined domain, but imputes values on the refined elements. 

The min-extension characterises a large class of extensions for which the Möbius inversion is sparse and tractable, as shown in the next section. 
That said, this extension is not asserted to be the right semantics for every application---though in the context of causality or information theory it is commonly used \cite{barrett2015exploration,jansma2026decomposing,luppi2024synergistic,mediano2021towards}.

\subsection{The threshold-chain theorem}

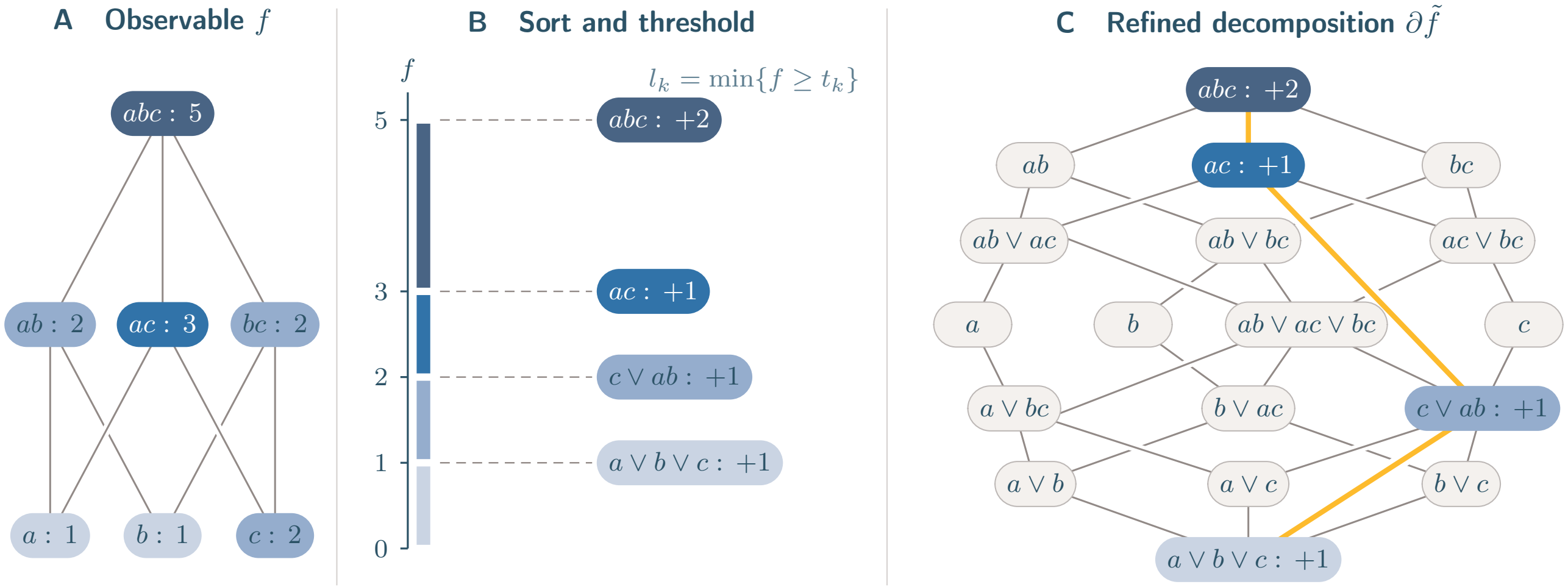
\begin{figure*}[t]
\centering
\colorlet{tcInk}{MidnightBlue!48!black}
\colorlet{tcLine}{Gray!92!Brown}
\colorlet{tcPaper}{Apricot!5!white}
\colorlet{tcGold}{Goldenrod!55!BurntOrange}
\colorlet{tcBlue}{RoyalBlue!78!black}
\colorlet{tcLa}{tcBlue!20!tcPaper}
\colorlet{tcLb}{tcBlue!44!tcPaper}
\colorlet{tcLc}{tcBlue!94!white}
\colorlet{tcLd}{tcBlue!65!black}
\pgfdeclarelayer{tcThresholdLinks}
\pgfsetlayers{tcThresholdLinks,main}
\begin{tikzpicture}[text=tcInk,font=\small,
 tcEdge/.style={draw=tcLine,line width=.57pt},
 tcOver/.style={tcEdge,preaction={draw=white,line width=2.7pt}},
 tcCell/.style={scale=.92,rounded corners=7pt,minimum height=5.3mm,minimum width=9.2mm,
    inner xsep=4pt,inner ysep=1pt,outer sep=0pt,text height=1.65ex,text depth=.32ex},
 tcZero/.style={tcCell,fill=Gray!9!tcPaper,draw=tcLine!58,line width=.38pt},
 La/.style={tcCell,fill=tcLa}, Lb/.style={tcCell,fill=tcLb},
 Lc/.style={tcCell,fill=tcLc,text=white}, Ld/.style={tcCell,fill=tcLd,text=white},
 tcTitle/.style={font=\sffamily\bfseries\small}]
\foreach \x in {3.78,9.75} \draw[tcLine!35,line width=.4pt] (\x,-.1)--(\x,6.16);
\node[tcTitle] at (1.89,6.02) {A\quad Observable $f$};
\node[tcTitle] at (6.76,6.02) {B\quad Sort and threshold};
\node[tcTitle] at (13.67,6.02) {C\quad Refined decomposition $\partial \tilde f$};

\begin{scope}[xshift=1.89cm]
\node[Ld] (top) at (0,5.02) {$abc:\,5$};
\node[Lb] (pab) at (-1.22,2.73) {$ab:\,2$};
\node[Lc] (pac) at (0,2.73)     {$ac:\,3$};
\node[Lb] (pbc) at (1.22,2.73)  {$bc:\,2$};
\node[La] (sa) at (-1.22,.44) {$a:\,1$};
\node[La] (sb) at (0,.44)     {$b:\,1$};
\node[Lb] (sc) at (1.22,.44)  {$c:\,2$};
\begin{pgfonlayer}{tcThresholdLinks}
 \foreach \p in {pab,pac,pbc} \draw[tcEdge] (top.center)--(\p.center);
 \draw[tcEdge] (sa.center)--(pab.center)--(sb.center)--(pbc.center)--(sc.center);
 \draw[tcOver] (sa.center)--(pac.center)--(sc.center);
\end{pgfonlayer}
\end{scope}

\begin{scope}
\draw[tcInk,line width=.6pt] (4.55,.30)--(4.55,5.25);
\node[anchor=south,font=\footnotesize] at (4.55,5.25) {$f$};
\foreach \t/\lab in {0/0,1/1,2/2,3/3,5/5} {
  \draw[tcInk,line width=.6pt] (4.47,.30+.93*\t)--(4.55,.30+.93*\t);
  \node[anchor=east,font=\footnotesize] at (4.45,.30+.93*\t) {$\lab$};
}
\foreach \ta/\tb/\c in {0/1/tcLa,1/2/tcLb,2/3/tcLc,3/5/tcLd}
  \draw[\c,line width=4.2pt] (4.72,.30+.93*\ta+.04)--(4.72,.30+.93*\tb-.04);
\node[anchor=west,font=\footnotesize,text=tcInk!70] at (7.05,5.38) {$l_k=\min\{f\ge t_k\}$};
\foreach \t/\st/\lab in {1/La/a\lor b\lor c:\,+1,2/Lb/c\lor ab:\,+1,3/Lc/ac:\,+1,5/Ld/abc:\,+2} {
  \draw[tcLine,line width=.45pt,densely dashed] (4.9,.30+.93*\t)--(6.55,.30+.93*\t);
  \node[\st,anchor=west] at (6.6,.30+.93*\t) {$\lab$};
}
\end{scope}

\begin{scope}[xshift=13.67cm]
\node[Ld] (t) at (0,5.28) {$abc:\,+2$};
\node[La] (bot) at (0,.18) {$a\lor b\lor c:\,+1$};
\node[tcZero] (uab) at (-2.31,4.46) {$ab$};
\node[Lc]     (uac) at (0,4.46)     {$ac:\,+1$};
\node[tcZero] (ubc) at (2.31,4.46)  {$bc$};
\node[tcZero] (dab) at (-2.31,1) {$a\lor b$};
\node[tcZero] (dac) at (0,1)     {$a\lor c$};
\node[tcZero] (dbc) at (2.31,1)  {$b\lor c$};
\node[tcZero] (va) at (-2.54,3.64) {$ab\lor ac$};
\node[tcZero] (vb) at (0,3.64)     {$ab\lor bc$};
\node[tcZero] (vc) at (2.54,3.64)  {$ac\lor bc$};
\node[tcZero] (wa) at (-2.54,1.82) {$a\lor bc$};
\node[tcZero] (wb) at (0,1.82)     {$b\lor ac$};
\node[Lb]     (wc) at (2.54,1.82)  {$c\lor ab:\,+1$};
\node[tcZero] (m) at (.63,2.73) {$ab\lor ac\lor bc$};
\node[tcZero] (ra) at (-2.99,2.73) {$a$};
\node[tcZero] (rb) at (-1.25,2.73) {$b$};
\node[tcZero] (rc) at (2.99,2.73)  {$c$};
\begin{pgfonlayer}{tcThresholdLinks}
 \foreach \j in {ab,ac,bc} \draw[tcEdge] (t.center)--(u\j.center) (d\j.center)--(bot.center);
 \foreach \rowA/\rowB in {u/v,d/w}{
   \draw[tcEdge] (\rowB a.center)--(\rowA ab.center)--(\rowB b.center)--(\rowA bc.center)--(\rowB c.center);
   \draw[tcOver] (\rowB a.center)--(\rowA ac.center)--(\rowB c.center);
 }
 \foreach \i in {a,b,c} \draw[tcEdge] (v\i.center)--(r\i.center)--(w\i.center);
 \draw[tcEdge] (vb.center)--(m.center)--(wb.center) (vc.center)--(m.center)--(wc.center);
 \draw[tcOver] ([xshift=4mm,yshift=.9mm]va.center)--([xshift=-6mm,yshift=1.6mm]m.center)
               ([xshift=4mm,yshift=-.9mm]wa.center)--([xshift=-6mm,yshift=-1.6mm]m.center);
 \draw[white,line width=4.6pt,line cap=round,line join=round] (bot.center)--(wc.center)--(uac.center)--(t.center);
 \draw[tcGold,line width=1.6pt,line cap=round,line join=round] (bot.center)--(wc.center)--(uac.center)--(t.center);
\end{pgfonlayer}
\end{scope}
\end{tikzpicture}%
\caption{\textbf{A refined decomposition can be obtained simply by sorting the original measurements.} 
\textbf{(A)} A monotone observable $f$ on the seven non-empty subsets of three sources, coloured by value. \textbf{(B)} Each distinct value $t_k$ defines a threshold. The minimal subsets satisfying $f\geq t_k$ determine a refined part $l_k$. 
The length of each coloured segment gives the corresponding coefficient $t_k-t_{k-1}$, with $t_0=0$. 
\textbf{(C)} Under the min-extension, the resulting four parts form a nested chain carrying all non-zero interaction coefficients. The remaining parts have zero coefficient, and the refined lattice need never be constructed.}
\label{fig:threshold}
\end{figure*}

A convenient property of the min-extension is that, while the Birkhoff refinement may be much larger than $\cP$, the decomposition $\partial \tilde v$ can be efficiently calculated when $v$ is monotone on $\cP$. 
Consider the superlevel sets of $v$
\begin{equation}
  L_k:=\{x\in \cP:v(x)\geq t_k\}
  \label{eq:threshold-sets}
\end{equation}
where $0<t_1<\cdots<t_r$ are the distinct positive values of $v$ ordered by magnitude and $t_0:=0$. 
Note that  ${L_r\subset L_{r-1}\subset\cdots\subset L_1\subseteq P}$.  

\begin{theorem}[Threshold representation]
\label{thm:threshold}
Let $v:\cP \to \mathbb{R}$ be a monotone nonnegative function on a finite, non-empty mereology $\cP$. Let $L_k$ be the superlevel set associated to distinct positive value $t_k$, with set of minimal elements $l_k := \min L_k$.  Let $\tilde v$ be the min-extension of $v$ as defined in Eq.~\ref{eq:min-extension}, and define its Möbius inverse by $\tilde v(x)=\sum_{y\leq x}\partial \tilde v(y)$.  Then,
\begin{equation}
  \partial \tilde v
  =\sum_{k=1}^{r}(t_k-t_{k-1})\,\delta_{l_k}.
  \label{eq:threshold-spectrum}
\end{equation}
Thus, $\partial \tilde v$ is nonnegative, supported on one nested threshold sequence of length at most $|\cP|$. This maximum is reached when all original values are positive and distinct.
\end{theorem}

The proof is based on a well-known identity for necessity measures \cite{grabisch2009belief}, and is given in Appendix~\ref{si:sec:min-extension}. Crucially, this sparse support of the Birkhoff lift does not make the refinement superfluous. Indeed, while the values of $\tilde v$ are determined by the original $v$, $\tilde v$ solves a different attribution problem that did not exist in the original coarser language of parts. 

The Möbius inversion is a linear operation, so positive mixtures of min-extensions also have nonnegative Möbius inversions, with support on the union of the component threshold sequences (proof in Appendix~\ref{si:sec:positive-mixtures}). This is a useful property for many applications, including information decomposition, where one often averages over multiple target outcomes (see Sec.~\ref{sec:ClassicalInfo}). 
For monotone observables, the min-extension also admits a canonical algebraic characterisation: it is the unique extension that preserves meets in the refined mereology (\cref{prop:catchar}), and the pointwise largest monotone extension consistent with the original measurements. Categorically, it corresponds to the right Kan extension of $v$ along the embedding of $P$ into $D(P)$ (see Appendix~\ref{app:categorical}).

\subsection{Compact and tractable computation}

Theorem \ref{thm:threshold} also has important computational consequences. 
Once the $|\cP|$ original values are available, sorting them is enough to recover a compact incremental representation of the complete refined spectrum in $O(|\cP|\log |\cP|)$ time; the refined lattice never needs to be constructed.

Let us illustrate these advantages in a concrete example. The Birkhoff refinement $D(\cB_N)$ of the subset mereology has $d_n-2$ elements, where $d_n$ is the $n$-th Dedekind number (see Figure~\ref{fig:threshold}). At $n=6$, it has $D(6)-2=7{,}828{,}352$ elements, while Eq.~\eqref{eq:threshold-spectrum} has at most $2^6-1=63$ active components. The reduction is from a doubly exponential (namely, Dedekind scaling) problem to sorting $|\cP|$ values. Estimating those $|\cP|$ measurements can itself be computationally or experimentally expensive, but this double-exponential speedup makes their refined decomposition tractable. 

\section{Applications}

\subsection{Characterisation of information processing of logic gates}
\label{sec:ClassicalInfo}
 
We first show how mereology refinement can help to gain more precise insight into informational structures.

\begin{figure*}[t]
    \centering
\begingroup%
\definecolor{bcInk}{HTML}{183346}%
\definecolor{bcMuted}{HTML}{405B6D}%
\definecolor{bc0}{HTML}{E5B34D}%
\definecolor{bc1}{HTML}{DDEEF7}%
\definecolor{bc2}{HTML}{94C7E4}%
\definecolor{bc3}{HTML}{4789BE}%
\definecolor{bc4}{HTML}{134675}%
\resizebox{\linewidth}{!}{%
\begin{tikzpicture}[x=1bp,y=-1bp,
 every node/.style={inner sep=0pt,outer sep=0pt,text=bcInk,font=\sffamily\small},
 letter/.style={anchor=base west,text=black,font=\sffamily\bfseries\large},
 gate/.style={font=\sffamily\fontsize{6}{7}\selectfont,text=bcMuted}]
\path[use as bounding box] (0,0) rectangle (520,184);
\node[letter] at (1,10) {A};
\node at (99,6) {$f(x,y,1)$};
\node[rotate=90] at (5,100) {$f(x,y,0)$};
\begin{scope}[shift={(35,36)},x=8bp,y=-8bp]
\foreach \i/\g in {0/$0$,1/$1$,2/$x$,3/$\bar x$,4/$y$,5/$\bar y$,6/XOR,7/XNOR,8/AND,9/NAND,10/OR,11/NOR,12/$x\land\bar y$,13/$x\to y$,14/$\bar x\land y$,15/$y\to x$}{
 \node[gate,anchor=east] at (-.32,\i+.5) {\g};
 \node[gate,rotate=90,anchor=west] at (\i+.5,-.32) {\g};
}
\foreach \row [count=\i from 0] in {
 {0,0,1,1,1,1,1,1,4,2,2,4,4,2,4,2},
 {0,0,1,1,1,1,1,1,2,4,4,2,2,4,2,4},
 {1,1,0,0,3,3,1,1,2,3,2,3,2,3,3,2},
 {1,1,0,0,3,3,1,1,3,2,3,2,3,2,2,3},
 {1,1,3,3,0,0,1,1,2,3,2,3,3,2,2,3},
 {1,1,3,3,0,0,1,1,3,2,3,2,2,3,3,2},
 {1,1,1,1,1,1,0,0,4,3,3,4,3,4,3,4},
 {1,1,1,1,1,1,0,0,3,4,4,3,4,3,4,3},
 {4,2,2,3,2,3,4,3,1,1,4,2,1,3,1,3},
 {2,4,3,2,3,2,3,4,1,1,2,4,3,1,3,1},
 {2,4,2,3,2,3,3,4,4,2,1,1,3,1,3,1},
 {4,2,3,2,3,2,4,3,2,4,1,1,1,3,1,3},
 {4,2,2,3,3,2,3,4,1,3,3,1,1,1,2,4},
 {2,4,3,2,2,3,4,3,3,1,1,3,1,1,4,2},
 {4,2,3,2,2,3,3,4,1,3,3,1,2,4,1,1},
 {2,4,2,3,3,2,4,3,3,1,1,3,4,2,1,1}%
}{
 \foreach \n [count=\j from 0] in \row {
  \fill[bc\n] (\j,\i) rectangle ++(1,1);
 }
}
\foreach \j in {1,...,15} {
 \draw[white,line width=.42bp] (\j,0)--(\j,16) (0,\j)--(16,\j);
}
\end{scope}
\node[anchor=west,font=\sffamily\footnotesize] at (173,67) {Terms saved};
\foreach \i/\lab in {0/0 (tie),1/1,2/2,3/3,4/4}{
 \fill[bc\i] (173,76+12*\i) rectangle ++(9,9);
 \node[anchor=west,font=\sffamily\footnotesize] at (186,80.5+12*\i) {\lab};
}
\node[letter] at (232,10) {B};
\begin{scope}[shift={(194.175,157)},x=49bp,y=2.06bp,
  every node/.style={inner sep=0pt,outer sep=0pt,text=black,font=\sffamily\footnotesize}]
  \colorlet{subset}{bc3}
  \colorlet{mmi}{bc0}
  \foreach \n/\smean/\mmean/\serr/\merr in {
    2/1.875/1.375/1.1659223816/0.6959705454,
    3/5.3984375/3.2109375/2.0013270744/1.1835615198,
    4/13.222137451171875/6.981536865234375/2.4465979891/1.6741171243,
    5/29.4565625/15.647675/2.3873201360/2.7799211166,
    6/61.7754725/37.3163/2.0502196005/4.8865610613
  } {
    \foreach \offset/\barcolor/\avg/\err in {-.175/subset/\smean/\serr,.175/mmi/\mmean/\merr} {
      \fill[\barcolor] (\n+\offset-.175,0) rectangle (\n+\offset+.175,\avg);
      \draw[line width=.55bp] (\n+\offset,\avg-\err) -- (\n+\offset,\avg+\err);
      \foreach \y in {\avg-\err,\avg+\err}
        \draw[line width=.55bp] (\n+\offset-.025,\y) -- ++(.05,0);
    }
    \draw (\n,0) -- ++(0,-2.5bp) node[below=2bp] {\n};
  }
  \draw[line width=.6bp] (1.425,65) -- (1.425,0) -- (6.575,0);
  \foreach \tick in {0,10,...,60}
    \draw (1.425,\tick) -- ++(-2.5bp,0) node[left=2bp] {\tick};
  \node[below=15bp,font=\sffamily\small] at (4,0) {Number of inputs ($N$)};
  \node[rotate=90,font=\sffamily\small] at (.89,32.5) {Number of non-zero terms};
  \fill[subset] (1.55,59) rectangle (1.8,61.5);
  \node[anchor=west] at (1.90,60.25) {Subset mereology ($\mathcal B_N$)};
  \fill[mmi] (1.55,54) rectangle (1.8,56.5);
  \node[anchor=west] at (1.90,55.25) {Refined mereology ($\mathcal D(B_N)$)};
\end{scope}
\end{tikzpicture}%
}%
\endgroup%
 \caption{\textbf{A richer mereology can yield a sparser decomposition.}
\textbf{(A)} Each cell represents one of the 256 three-input Boolean functions, specified by the restrictions $f(x,y,0)$ and $f(x,y,1)$. Colour indicates the number of non-zero terms saved by refinement. 
\textbf{(B)} Mean numbers of non-zero coefficients for Boolean functions with independent fair inputs.
For each function, the subset count is the smaller support under inclusion and reverse inclusion.
Results for $n=2,3,4$ are complete censuses, while $n=5,6$ use 400,000 uniformly sampled truth tables per size. Error bars show the standard deviation across functions.}
 \label{fig:boolean-sparsity}
\end{figure*}
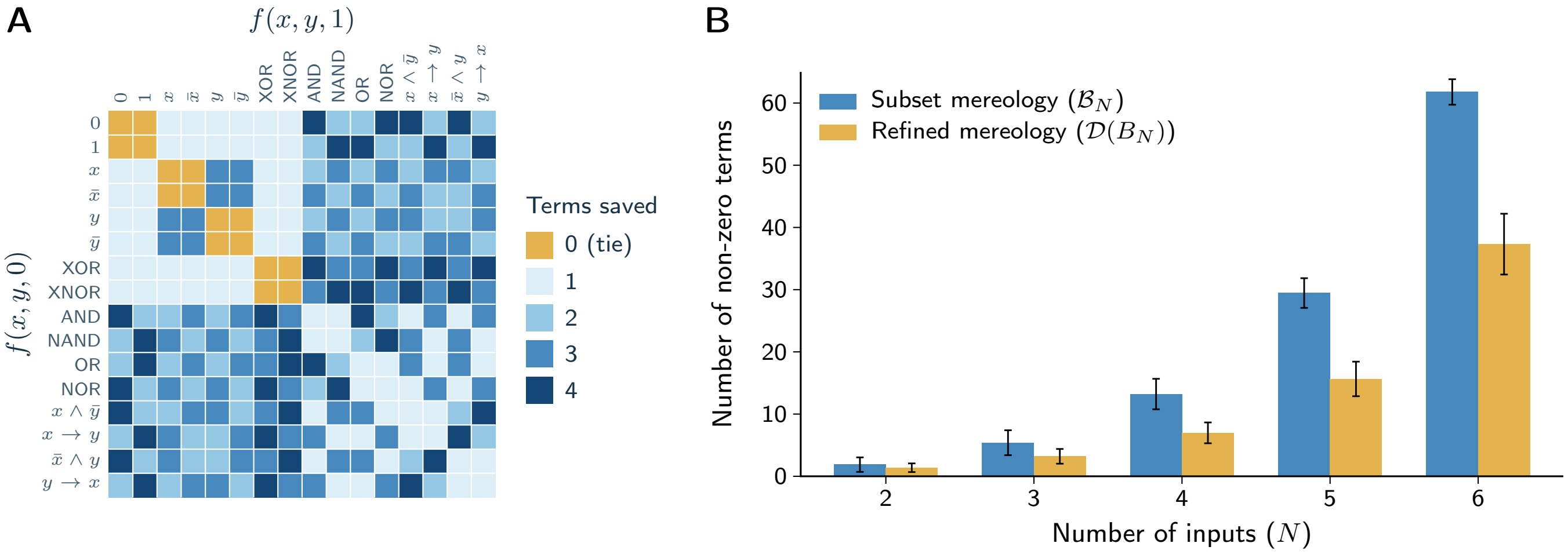

\subsubsection{Coarse descriptions can hide interactions}
\label{subsec:info_intro}
The total information that a set of predictors $X_1,\ldots,X_n$ provide about a target variable $Y$ is captured by Shannon's mutual information $I(X_1,\dots,X_n;Y)$~\cite{shannon1948mathematical}. 
This quantity can be investigated using the subset mereology $\cB_N := C(\cN)$ by studying how $v(A)=I(X_A;Y)$ varies among subsets. Note that this is nonnegative and monotone under adding sources; its Möbius inversion $\partial I$ is known as the interaction information \cite{mcgill1954multivariate,yeung1991new,baudot2019topological,jansma2023higher}.

A substantial body of work has argued that the subset mereology is too coarse to properly decompose the mutual information, and more resolution is needed~\cite{williams2010nonnegative,gutknecht2021bits,rauh2017secret,rosas2015understanding}. 
To illustrate this, consider $R_0,A,B$ to be independent fair coins and take $X_1=(R_0,A)$, $X_2=(R_0,B)$, and $Y=(R_0,A(\texttt{xor})B)$ where $A(\texttt{xor})B$ is the exclusive-or of $A$ and $B$.  
A direct calculation shows that $I(X_1;Y)=I(X_2;Y)=1$ and $I(X_1,X_2;Y)=2$ bits, so $\partial v(\{X_1,X_2\})=0$, even though $X_1$ and $X_2$ clearly interact. 
As another example, consider a fair coin $Y$ that is copied into three different variables $X_1=X_2=X_3=Y$. Decomposing $I(X_1,X_2,X_3;Y)$ on the subset mereology  yields non-zero values for all terms (see \cref{fig:birkhoff-example}B), even though this corresponds to a single shared bit.


\subsubsection{A sparse exact MMI decomposition}
Let us address this problem via mereological refinement. Building the min-extension of Shannon's mutual information yields the extension $I^{\mathrm{MMI}}: D(\cB_N) \to \mathbb{R}$ given by 
\begin{equation}
  I^{\mathrm{MMI}}(a)
  :=\min_{A\in a}I(X_A;Y). 
  \label{eq:mmi}
\end{equation}
Non-negativity and nested support of $\partial I^{\mathrm{MMI}}$ are guaranteed by Theorem~\ref{thm:threshold}. 
One can then use Eq.~\eqref{eq:mobius-intro} to decompose this extension, whose result is equivalent to the well-known `minimum mutual information' (MMI) information decomposition~\cite{barrett2015exploration,jansma2025fast}, which has important theoretical properties and is often used for practical numerical analyses~\cite{gomes2023orders,luppi2022synergistic,luppi2024synergistic,saputo2026partial,proca2022synergistic,liardi2025null}.

Evaluating $\partial I^{\mathrm{MMI}}$ on a term like $a=\{\{1\},\{2,3\}\}$ gives the redundant information that is available from both source 1 alone or from sources 2 and 3 together. 
In the example above with $R_0,A$ and $B$, decomposing $I(X_A;Y)$ on this refined mereology yields
\begin{align}
  \partial I^{\mathrm{MMI}} = \delta_{\{\{X_1\},\{X_2\}\}} + \delta_{\{\{X_1,X_2\}\}},
\end{align}
where $\delta_\beta(\alpha)=1$ if $\alpha=\beta$ and zero otherwise. 
The MMI decomposition thus separates contributions from the redundant copy and synergistic XOR, and gives a nonnegative decomposition of the information that reveals the higher-order structure missed by the coarser interaction information.
Similarly, the example where $X_1=X_2=X_3=Y$ (Figure~\ref{fig:birkhoff-example}) has the exceptionally concise decomposition
\begin{align}
    \partial I^{\mathrm{MMI}} = \delta_{\{\{X_1\},\{X_2\},\{X_3\}\}}.
\end{align}

As an empirical way to evaluate to what degree a refined mereology is adequate to study information structures in general, we used it to decompose the information effects taking place in arbitrary Boolean circuits. 
Concretely, we considered Boolean functions $Y=f(X_1,\ldots,X_n)$ driven by random inputs, and used Eq.~\eqref{eq:mobius-intro} to decompose the resulting information $I(X_1,\dots,X_n;Y)$ according to the subset ($\cB_n$) and refined ($D(\cB_n)$) mereologies.

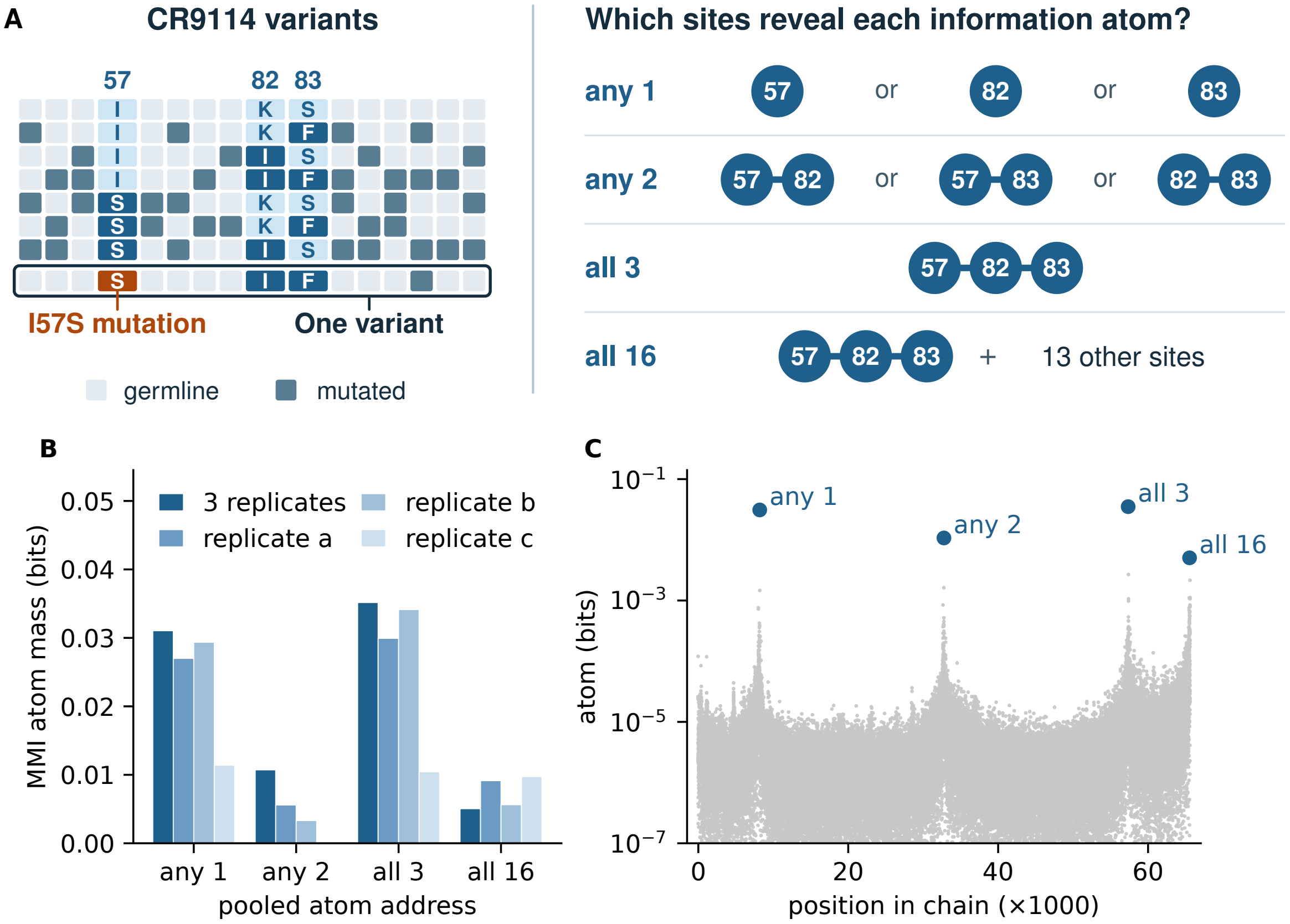
\begin{figure*}[t]
    \centering
    \resizebox{0.9\linewidth}{!}{%
%
%
\begingroup%
\definecolor{crBlue}{HTML}{1F5F8B}%
\definecolor{crInk}{HTML}{152C3C}%
\definecolor{crGerm}{HTML}{E3EBF0}%
\definecolor{crMut}{HTML}{587C91}%
\definecolor{crHighlight}{HTML}{CEE5F4}%
\definecolor{crMuted}{HTML}{405967}%
\definecolor{crRule}{HTML}{D6E0E5}%
\definecolor{crDivider}{HTML}{B3C5CF}%
\def\crFont#1{\normalfont\fontfamily{phv}\fontsize{#1bp}{13bp}\selectfont}%
\begin{tikzpicture}[x=1bp,y=-1bp,line join=round,line cap=round,
 every node/.style={inner sep=0pt,outer sep=0pt,text=crInk,font=\crFont{10.5}},
 crhead/.style={anchor=base,font=\crFont{11.5}\bfseries},
 crrow/.style={anchor=base west,font=\crFont{11}\bfseries,text=crBlue},
 crsite/.style={circle,minimum size=20.1bp,fill=crBlue,text=white,
                font=\crFont{9.5}\bfseries}]
\path[use as bounding box] (0,0) rectangle (519.59628,166);
\node[anchor=base west,text=black,font=\crFont{10.5}\bfseries] at (12.28,14.794) {A};
\node[crhead] at (112,15.2) {CR9114 variants};
\node[crhead,anchor=base west] at (236,15.2) {Which sites reveal each information atom?};
\draw[crDivider,line width=.88bp] (216,6) -- (216,155);
\foreach \y in {56,90,124} \draw[crRule,line width=.7bp] (236,\y) -- (505,\y);
\def\crSingle#1#2#3{\node[crsite] at (#1,#2) {#3};}
\def\crPair#1#2#3#4{%
  \draw[crBlue,line width=2.5bp] (#1-11.75,#2) -- (#1+11.75,#2);
  \crSingle{#1-11.75}{#2}{#3}\crSingle{#1+11.75}{#2}{#4}}
\def\crTriple#1#2{%
  \draw[crBlue,line width=2.5bp] (#1-23.5,#2) -- (#1+23.5,#2);
  \crSingle{#1-23.5}{#2}{57}\crSingle{#1}{#2}{82}\crSingle{#1+23.5}{#2}{83}}
\node[crrow] at (236,42.6) {any 1};
\crSingle{310}{39}{57} \crSingle{394}{39}{82} \crSingle{478}{39}{83}
\node[crrow] at (236,76.6) {any 2};
\crPair{310}{73}{57}{82} \crPair{394}{73}{57}{83} \crPair{478}{73}{82}{83}
\foreach \x in {352,436} \foreach \y in {39,73}
    \node[text=crMuted,font=\crFont{10}] at (\x,\y) {or};
\node[crrow] at (236,110.6) {all 3};
\crTriple{394}{107}
\node[crrow] at (236,144.6) {all 16};
\crTriple{344}{141}
\node[text=crMuted,font=\crFont{12}] at (391,141) {+};
\node at (443,141) {13 other sites};

\def\crVariant#1#2{%
  \foreach \bit [count=\j] in {#2}{%
    \pgfmathsetmacro{\crY}{46+9*(#1-1)+3*(#1==8)}
    \pgfmathsetmacro{\crX}{{22.65,32.75,42.85,56.15,69.45,79.55,89.65,99.75,113.05,129.55,142.85,152.95,163.05,173.15,183.25,193.35}[\j-1]}
    \ifnum\bit=0 \def\crTile{crGerm}\def\crMark{crHighlight}\def\crLetter{crBlue}%
    \else \def\crTile{crMut}\def\crMark{crBlue}\def\crLetter{white}\fi
    \def\crAA{}%
    \ifnum\j=4  \def\crAA{\ifnum\bit=0 I\else S\fi}\fi
    \ifnum\j=9  \def\crAA{\ifnum\bit=0 K\else I\fi}\fi
    \ifnum\j=10 \def\crAA{\ifnum\bit=0 S\else F\fi}\fi
    \ifnum#1=8 \ifnum\j=4 \def\crMark{crAccent}\fi\fi
    \ifx\crAA\empty
      \fill[\crTile,rounded corners=1bp] (\crX-4.3,\crY-3.98) rectangle ++(8.6,7.96);
    \else
      \fill[\crMark,rounded corners=1bp] (\crX-7.5,\crY-3.98) rectangle ++(15,7.96);
      \node[text=\crLetter,font=\crFont{8.1}\bfseries] at (\crX,\crY) {\crAA};
    \fi
  }}
\definecolor{crAccent}{HTML}{AD470C}
\foreach \x/\site in {56.15/57,113.05/82,129.55/83}
  \node[anchor=base,text=crBlue,font=\crFont{9.5}\bfseries] at (\x,38) {\site};
\crVariant{1}{0,0,0,0,0,0,0,0,0,0,0,0,0,0,0,0}
\crVariant{2}{1,0,0,0,0,1,0,0,0,1,1,0,0,1,0,0}
\crVariant{3}{0,0,1,0,0,0,0,1,1,0,0,1,0,0,0,1}
\crVariant{4}{0,1,1,0,0,0,1,0,1,1,1,0,1,1,1,0}
\crVariant{5}{1,0,1,1,1,1,0,0,0,0,1,0,1,0,0,1}
\crVariant{6}{0,1,0,1,1,0,1,1,0,1,0,1,1,0,0,0}
\crVariant{7}{1,1,0,1,0,1,0,0,1,0,1,1,0,1,1,1}
\crVariant{8}{0,0,0,1,0,0,0,0,1,1,0,0,0,1,0,0}
\draw[crInk,rounded corners=2bp,line width=1.15bp] (16.45,106.15) rectangle ++(183.1,11.7);
\draw[crAccent,line width=1bp] (56.15,116) -- (56.15,123);
\draw[crInk,line width=1bp] (153,118) -- (153,123);
\node[anchor=base,font=\crFont{10.5}\bfseries,text=crAccent] at (56.15,132) {I57S mutation};
\node[anchor=base,font=\crFont{10.5}\bfseries] at (153,132) {One variant};
\fill[crGerm,rounded corners=1bp] (44,150) rectangle ++(8,8);
\fill[crMut,rounded corners=1bp] (117,150) rectangle ++(8,8);
\node[anchor=base,font=\crFont{9.5}] at (77,157.5) {germline};
\node[anchor=base,font=\crFont{9.5}] at (150,157.5) {mutated};
\end{tikzpicture}%
\endgroup%
%
    }\par
    \nointerlineskip
    \includegraphics[width=0.85\linewidth]%
        {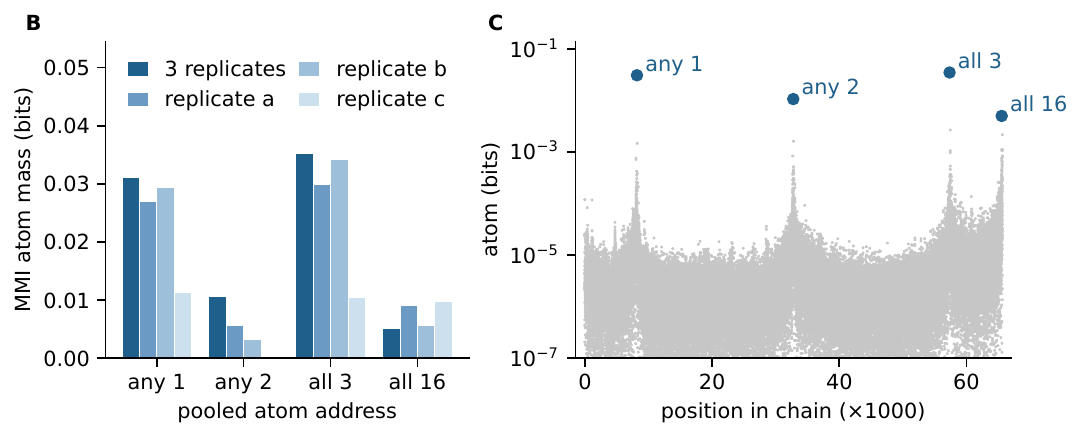}
    \caption{\textbf{Refined information decomposition of antibody binding.}
\textbf{(A)} Each row illustrates a variant of the CR9114 antibody, with each column representing one of 16 sites at which the amino acid can take either its germline or mutated form. The four largest information atoms are illustrated on the right, with connected circles denoting joint observation (conjunctive elements), and `or' denoting disjunction.
\textbf{(B)} The three largest atoms involve precisely the mutations that \citet{phillips2021binding} identified as contributing synergistically. Refinement disentangles the different contributions that the 3-way interaction on $\cB_{16}$ conflates. These four contributions are recovered across biological replicates, except for the `any 2' atom in \textit{replicate c}.
\textbf{(C)}~Across the full chain of 65,535 positive components on $D(\cB_{16})$, four peaks stand out, corresponding to the three contributions involving mutations I57S, K82I and S83F, and a smaller contribution capturing synergy among all 16 sites.}
    \label{fig:antibodies}
\end{figure*}

We analysed the degree of parsimony with which each mereology explains different Boolean functions, operationalised in terms of how many non-zero effects the mereological decomposition provides. 
Results show that the refined decomposition provides descriptions that use substantially fewer active coefficients (see Figure~\ref{fig:boolean-sparsity}). Note that the increased sparsity holds in absolute terms, not only relative to the vastly larger refined lattice (for technical details of the analysis, see Appendix~\ref{si:sec:boolean-census}).

\subsection{Refining mutational interactions reveals redundancy and synergy in antigen binding  \label{sec:empirical}}

A central question in evolutionary biology is how mutations combine to shape a phenotype~\cite{starr2016epistasis,johnson2023epistasis}. 
Even when several mutations are known to interact, it remains unclear to what extent their contributions are complementary, redundant, or synergistic~\cite{hu2013information}. 

To investigate this question, we turn to the experimental antibody binding landscape characterised by Phillips et al.~\cite{phillips2021binding}, who generated all $2^{16}=65{,}536$ variants of the CR9114 anti-influenza antibody across 16 mutational sites. 

We focus on the binding affinity of each variant to the H3 protein, and ask how many bits each set of mutations carries about the binding across three different biological replicates. This yields all $2^{16}$ values of the mutual information function on the power set of 16 mutations. Sorting these values gives the exact empirical partial information decomposition under the MMI measure. Note that solving the PID without Theorem \ref{thm:threshold} would require constructing a lattice with $d_{16}-2$ elements, where $d_{16}$ is the 16th Dedekind number, which is so large it is currently unknown (the middle layer of $D(\cB_{16})$ gives the lower bound $2^{\binom{16}{8}}-2>10^{3,874}$). 

All mutational coalition values were positive and distinct, giving a maximal chain of 65,535 nonnegative empirical components of $\partial I^{\mathrm{MMI}}$ on $D(\cB_{16})$. However, almost all values are vanishingly small. The full decomposition was calculated with \cref{thm:threshold}, and is shown in Figure \ref{fig:antibodies}. There is a clear set of three largest atoms, each involving mutations I57S, K82I and S83F, namely; (i) any 1: the redundancy among the three mutations, (ii) any 2: the redundancy among all possible pairs of the three, (iii) all 3: the synergy atom of the three mutations. The full synergy component among all 16 mutations was the fourth largest, and is reproduced in each replicate. This recapitulates the results of \citet{phillips2021binding}, who also identified these three mutations as having `strong synergistic interactions' when filtering the data by hand. Note, however, that in their context `synergy' suggests a set-interaction on $\cB_{16}$, whereas we now disentangle this three-way interaction into redundant, pairwise synergistic, and three-way synergistic components that any set-based measure conflates. To test biological reproducibility, we ran the same analysis separately on each biological replicate, now treating the binding variable as a binary outcome. This reproduced all results in each replicate, except for the `any 2' atom in replicate c, which is replaced by the atom `any 2 from (I57S,K82I,S83F), or the complement of (K82I,S83F)'. Reproducibility details are in Appendix~\ref{app:biomethods}.

\begin{figure*}[t]
\centering
\begingroup%
\definecolor{tcInk}{HTML}{183346}%
\definecolor{tcPlus}{HTML}{006880}%
\definecolor{tcLine}{HTML}{8499A5}%
\definecolor{tcFirst}{HTML}{154C84}%
\definecolor{tcTotal}{HTML}{B85500}%
\definecolor{tcOuter}{HTML}{E6F2FC}%
\definecolor{tcInner}{HTML}{B7D6EE}%
\resizebox{\linewidth}{!}{%
\begin{tikzpicture}[text=tcInk,font=\small,line cap=round,
 tcEdge/.style={draw=tcLine,line width=.57pt},
 tcOver/.style={tcEdge,preaction={draw=white,line width=2.7pt}},
 tcCell/.style={rounded corners=7pt,minimum height=5.3mm,minimum width=11mm,
   inner xsep=3.5pt,inner ysep=1pt,outer sep=0pt,text height=1.65ex,text depth=.32ex,
   font=\fontsize{8}{9}\selectfont},
 tcPart/.style={tcCell,fill=tcLine!12,draw=tcLine!62,line width=.38pt},
 tcNew/.style={tcCell,fill=tcPlus!10,draw=tcPlus!70,line width=.5pt},
 tcTitle/.style={font=\sffamily\bfseries\small,anchor=base,inner sep=0pt},
 tcNote/.style={font=\sffamily\fontsize{9}{10.5}\selectfont,align=center,inner sep=0pt},
 tcCost/.style={tcNote,font=\sffamily\bfseries\fontsize{9}{10}\selectfont}]
\path[use as bounding box] (0,0) rectangle (18.4,5.55);
\node[tcTitle,text=black,anchor=base west,font=\sffamily\bfseries\fontsize{11}{12}\selectfont] at (.32,5.16) {A};
\node[tcTitle,text=black,anchor=base west,font=\sffamily\bfseries\fontsize{11}{12}\selectfont] at (6.08,5.16) {B};
\node[tcTitle] at (3.15,5.16) {Cost of factorisation};
\node[tcTitle] at (8.35,5.16) {Partition lattice $\Pi(S)$};
\node[tcTitle] at (14.63,5.16) {Disjunctive lift $D(\Pi(S))$};
\begin{scope}[shift={(.02,5.50)},x=.0233cm,y=-.032cm]
\path[fill=tcOuter,draw=tcFirst!54,line width=.85pt]
 (18,127)..controls (7,97) and (27,68)..(79,67)
 ..controls (125,67) and (125,35)..(179,36)
 ..controls (251,36) and (259,123)..(206,148)
 ..controls (177,163) and (38,183)..cycle;
\path[fill=tcInner,draw=tcFirst!75,line width=.85pt]
 (102,129)..controls (104,96) and (138,77)..(191,80)
 ..controls (243,83) and (234,124)..(201,138)
 ..controls (161,155) and (100,158)..cycle;
\node[tcNote] at (58,105) {Product\\across\\some cut};
\node[tcNote] at (164,115) {Fully\\factorised};
\draw[tcFirst,line width=1.8pt] (74,34)--(79,67);
\draw[tcTotal,line width=1.5pt] (74,34)--(121,94);
\filldraw[fill=tcFirst,draw=white] (79,67) circle[radius=2.8pt];
\filldraw[fill=tcTotal,draw=white] (121,94) circle[radius=2.8pt];
\fill[tcInk] (74,34) circle[radius=3.1pt];
\node[font=\large] at (58,32) {$\psi$};
\node[tcCost,text=tcFirst] at (42,55) {First\\atom};
\node[tcCost,text=tcTotal] at (112,38) {Total};
\end{scope}
\begin{scope}[xshift=8.35cm]
\foreach \x in {-1.58,0,1.58}{
 \draw[tcEdge] (0,4.40)--(\x,2.4)--(0,.40);
}
\node[tcPart] at (0,4.40) {$A|B|C$};
\node[tcPart] at (0,.40) {$ABC$};
\foreach \x/\p in {-1.58/A|BC,0/B|AC,1.58/C|AB}{
 \node[tcPart] at (\x,2.40) {$\p$};
}
\end{scope}
\begin{scope}[xshift=14.63cm]
\foreach \x in {-2.48,0,2.48}{
 \draw[tcEdge] (0,4.40)--(\x,3.50);
 \draw[tcEdge] (\x,2.40)--(0,1.30);
}
\draw[tcEdge] (0,.40)--(0,1.30);
\draw[tcEdge] (-2.48,3.50)--(-2.48,2.40)--(0,3.50)--(2.48,2.40)--(2.48,3.50);
\draw[tcOver] (-2.48,3.50)--(0,2.40)--(2.48,3.50);
\node[tcPart] at (0,4.40) {$A|B|C$};
\node[tcPart] at (0,.40) {$ABC$};
\node[tcNew] at (0,1.30) {$A|BC\lor B|AC\lor C|AB$};
\foreach \x/\p in {-2.48/A|BC,0/B|AC,2.48/C|AB}{
 \node[tcPart] at (\x,3.50) {$\p$};
}
\node[tcNew] at (-2.48,2.40) {$A|BC\lor B|AC$};
\node[tcNew] at (0,2.40)     {$A|BC\lor C|AB$};
\node[tcNew] at (2.48,2.40)  {$B|AC\lor C|AB$};
\end{scope}
\end{tikzpicture}%
}%
\endgroup\par%
\includegraphics[width=\textwidth]{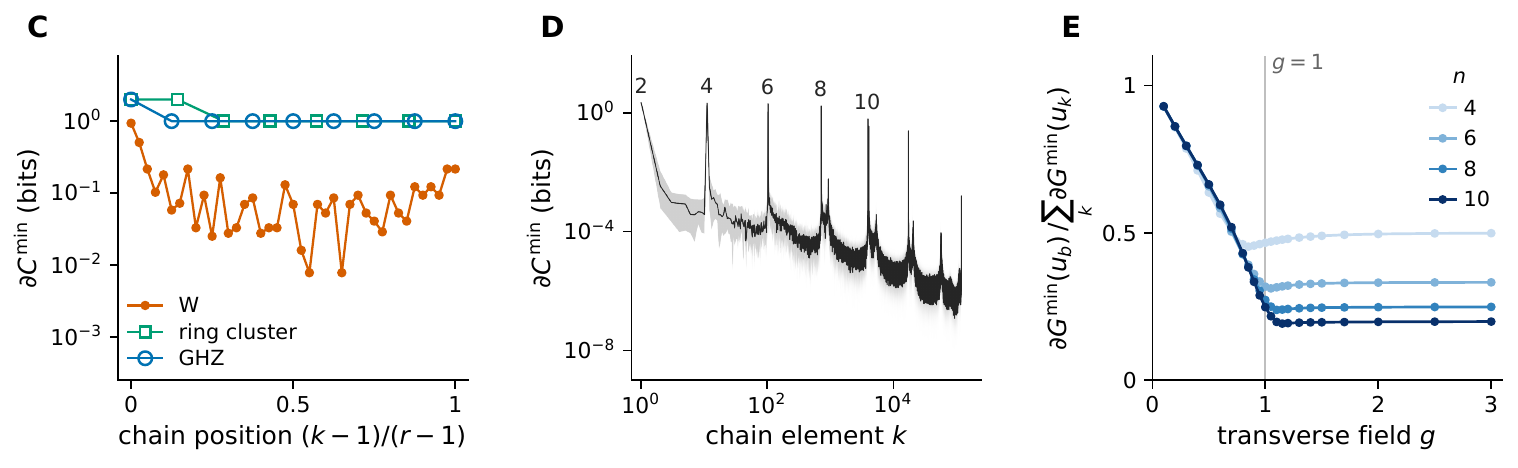}
\caption{\textbf{Refined partition decompositions disentangle quantum correlation.} \textbf{(A)} Both the entropic and geometric observables on $\Pi(S)$ can be interpreted as a distance to factorisable states. Their Möbius inversions $\partial C$ and $\partial G$ decompose the distance to fully factorisable states into incremental steps. The first component $u_{\text{bisep}}$ measures the distance to states that factorise across \emph{some} cut. \textbf{(B)} (\textit{Left}) The partition lattice of three subsystems, ordered from coarse (bottom) to fine (top). (\textit{Right}) Its disjunctive lift with elements like $A|BC\lor B|AC\lor C|AB$ that expresses biseparability.
\textbf{(C)} Coefficients of $\partial C^{\min}$ along its chain $u_b=u_1<u_2<\dots<u_r$ for ten-qubit GHZ,
W and ring-cluster states, with $C(\pi)$ evaluated on all 115{,}975 partitions. GHZ places 2~bits on $u_b$ and then 1~bit on each further level of $k$-separability. The ring cluster has a similarly short ladder. W spreads its
correlation over many small coefficients.
\textbf{(D)} The same decomposition for 20 Haar-random ten-qubit states: median (line) and 10th--90th
percentile (band). Nearly all of $C(\text{finest})\approx10$~bits sits in five jumps: the Page levels.
\textbf{(E)}~Transverse-field Ising ring ($n=4$--$10$, exact ground states): fraction of the refined
geometric decomposition on the first chain element,
$\partial G^{\min}(u_b)/\sum_k\partial G^{\min}(u_k)$. Deep in the ordered phase a single cut removes most of the geometric entanglement. In the paramagnet the share falls to $2/n$, as expected for locally entangled neighbours. The crossover at $g\approx1$ sharpens with $n$. The corresponding share for $C$ equals $2/n$ at every $g$, because $C$ depends only on the entropies of subsets.}
\label{fig:quantum_chains}
\end{figure*}
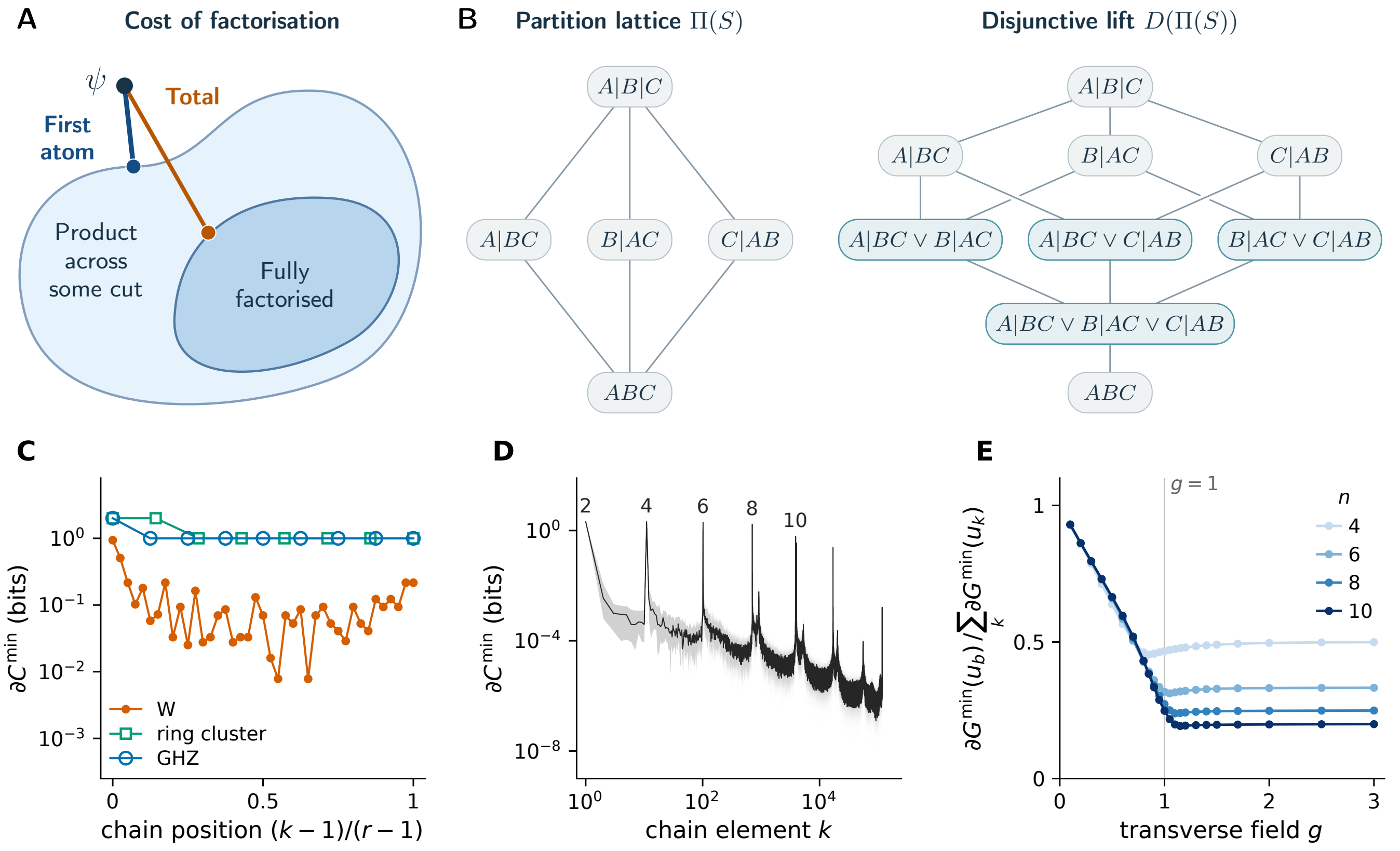

\subsection{Birkhoff refinement quantifies hierarchical quantum separability}
\label{sec:quantum}

\subsubsection{Quantum mereologies}
Quantum systems make the dependence on the chosen parts especially striking: a four-dimensional Hilbert space may describe one four-level system or two qubits, and entanglement is defined only after such a decomposition into subsystems has been specified. This makes quantum mereology different and more subtle than for classical systems \cite{zanardi2004tensor,carroll2021quantum}. 
Even when the elementary subsystems are fixed, subsets are not always the natural composite parts. For a pure state, the reduced states on a subset $A\subset S$ and its complement $S\setminus A$ have the same von Neumann entropy: $S(\psi_A)=S(\psi_{S\setminus A})$.
The entanglement therefore belongs naturally to the \emph{cut} between the two blocks, rather than to either subset separately. A more natural mereology for quantum systems is therefore the partition lattice $\Pi(S)$.

A standard observable on it is the correlation that measures the relative-entropy distance to the closest product state $\pi$~\cite{watanabe1960information,modi2010unified}:
\begin{equation}
  C_\rho(\pi) := D\Big(\rho\,\Big\|\,\bigotimes_{B\in\pi}\rho_B\Big)
  = \sum_{B\in\pi} S(\rho_B) - S(\rho),
  \label{eq:Crho}
\end{equation}
It is nonnegative, vanishes exactly when $\rho$ factorises across $\pi$, and cannot decrease under refinement.

\subsubsection{Birkhoff refinements reveal the entanglement hierarchy}

Quantum states are often described by their \emph{separability}, but $\Pi(S)$ is too coarse to express all notions of separability. A pure state is \emph{biseparable} if it factorizes across $A|BC$, \emph{or} across $B|AC$, \emph{or} across $C|AB$. No element of $\Pi(S)$ expresses this, but the antichain $u_\text{bisep}=\{A|BC,\,B|AC,\,C|AB\}$ does, and it is an element of the disjunctive lift $D(\Pi(S))$ (Fig.~\ref{fig:quantum_chains}). 
More generally, a pure state is $k$-separable if it factorizes across \emph{some} partition with at least $k$ blocks, and $k$-producible if it factorizes across some partition whose blocks have at most $k$ elements; the smallest such $k$ is its entanglement depth. Both are properties represented by elements of $D(\Pi(S))$, and each family forms a chain in $k$. A very similar approach to a hierarchical description of entanglement was taken by~\citet{szalay2015multipartite,szalay2019k}. There, the min-extension $C^{\min}_\rho(a)=\min_{\pi\in a}C_\rho(\pi)$ is called $\alpha$-mutual information, and $C^{\min}_\psi(u_\text{bisep})=2\min_A S(\psi_A)$ measures genuine multipartite entanglement of pure states. The next lift $C(D(\Pi(S)))$ labels the partial-separability classes, such as \emph{biseparable but not fully
separable}~\cite{szalay2015multipartite}.

Since $C_\rho$ is nonnegative and monotone, Theorem~\ref{thm:threshold} makes $\partial C^{\min}_\rho$ nonnegative and supported on a single chain, and $k$-separability, $k$-producibility and their combinations are all read off directly from this chain. For GHZ$_n$ it is the $k$-separability chain, with 2~bits at $k=2$ and 1~bit for each further $k$. For the W state on five qubits it interleaves the two concepts on the chain: 2-separable $\to$ 3-producible $\to$ 3-separable $\to$ 2-producible $\to$ 4-separable $\to$ 5-separable, so that W$_5$ carries less entropy across 3-producible partitions (1.94~bits) than to three-block partitions (2.42~bits, see Appendix~\ref{app:ghzw5}).

The decomposition remains computable at sizes where the lift cannot be built: for ten qubits $D(\Pi(S))$ has more than $10^{12{,}801}$ elements, whereas Theorem~\ref{thm:threshold} needs only the $115{,}975$ values of $C_\psi$. \cref{fig:quantum_chains} shows such ten-qubit decompositions of $C_{\rho}^{\min}$ for GHZ, W, ring cluster, and Haar states. \cref{fig:quantum_chains}C shows three different routes through $D(\Pi(S))$. All three states place their largest share of their total correlation on $u_\text{bisep}$, but allocate the rest differently. GHZ climbs the $k$-separability ladder as above. The ring cluster state and W decompositions are supported on different kinds of antichains. 

The decomposition of the Haar states in \cref{fig:quantum_chains}D shows that $\partial C^{\min}$ is only significantly nonzero for certain very specific antichains. This visualises Page's theorem~\cite{page1993average,foong1994proof}, which states that the entanglement entropy of typical pure states is close to maximal. For a partition $\pi$, its maximum is $\sum_{B\in\pi}\min(|B|,n-|B|)$, which means that typical states should see their entanglement change only when the balance of partition block sizes changes. This is indeed what these antichains capture: the first four jumps occur on the antichains of all cuts with at least $j=1,\dots,4$ qubits on each side, i.e.\ on the property ``the state factorizes across some cut that is at least this balanced''. The fifth peak occurs at the antichain of all partitions with no block size larger than 5; the 3801 partitions with sizes $5|5$, $4|4|2$, or $4|3|3$. The tiny coefficients in between record each state's small deviations from maximal entanglement.

\subsubsection{The monotonicity conjecture of multi-entropy is false}

\citet{gadde2022new} introduced a $q$-partite generalisation of the Rényi entropy of order $n$, called the multi-entropy. It is conjectured that this is also a monotone entanglement function on $\Pi(S)$ for any integers $n>0$ and $q>1$, which was subsequently proved for $q=3,n=2$ \cite{liu2025multiwavefunction}. 

This would make it a natural observable to decompose over $D(\Pi(S))$; however, Appendix~\ref{app:monotonicity_conjecture} gives a counterexample where merging two parties increases the multi-entropy. This violates the conjecture at $q=4,n=3$, which means that \cref{thm:threshold} does not apply to the multi-entropy so it cannot form the basis of a quantum analogue of the non-negative interaction information. 

\subsubsection{A geometric observable} 
Another established entanglement observable on $\Pi(S)$ is the geometric entanglement across a partition~\cite{wei2003geometric},
\begin{equation}
  G_\psi(\pi) := -\log_2 \max_{\phi\in\mathcal{P}(\pi)}
  \lvert\langle\phi|\psi\rangle\rvert^2,
  \label{eq:Gpsi}
\end{equation}
where $\mathcal{P}(\pi)$ is the set of pure states that are products across the blocks of $\pi$. $G_\psi$ is nonnegative, vanishes exactly when $\psi$ factorizes across $\pi$, and is monotone on $\Pi(S)$. The min-extension is a very natural extension of this, as the minimum of distances to several sets is the distance to their union:
\begin{equation}
  G^{\min}_\psi(a) = -\log_2 \max_{\phi\in\bigcup_{\pi\in a}\mathcal{P}(\pi)}
  \lvert\langle\phi|\psi\rangle\rvert^2,
  \label{eq:Gmin}
\end{equation}
which is the geometric entanglement relative to the states that factorize across at least one partition in $a$. Every element of $D(\Pi(S))$ thus carries a geometric measure. At $u_\text{bisep}$ it is a monotone function of the generalized geometric measure of genuine multipartite entanglement~\cite{sen2010channel,de2010bound}; on the antichain of all $K$-block partitions it gives the geometric $K$-separability hierarchy of Ref.~\cite{blasone2008hierarchies}. Theorem~\ref{thm:threshold} gives all of these in closed form.

Figure \ref{fig:quantum_chains}E shows how this decomposition reveals the phase transition of a transverse-field Ising ground state. The y-axis corresponds to the ratio of the geometric cost of making the state biseparable versus making it fully separable. At low field, making the state biseparable costs as much entanglement as making it fully separable, but at the critical field $g=1$ a phase transition in the entanglement organisation takes place: the correlations become mostly local nearest neighbour bonds. A bipartition cuts only 2 of these $n$ bonds, so the cost of biseparability settles on $\frac{2}{n}$.

\section{Discussion}
Decompositions of observables into interaction terms (epistatic effects~\cite{beerenwinkel2007epistasis}, Harsanyi dividends~\cite{harsanyi1959bargaining}, interaction information~\cite{mcgill1954multivariate}, cumulants~\cite{wortis1974linked}) presuppose an answer to a prior question: what counts as a part, and how do parts combine? 
Building on the principle that the Möbius inversion turns mereologies into decompositions~\cite{jansma2024mereological}, 
we have shown how mereologies can be systematically refined by promoting predicates about parts into parts in their own right. 
In doing this, our formalism highlights two distinct dimensions of higher-order interactions: the \emph{number} of components involved in an effect, and \emph{how} they participate in it. 
This, in turn, demonstrates that interactions are not absolute properties of a system, but are established relative to a language of parts---and refining that language can modify what interactions one considers.

Mereological refinement allows us to increase the resolution of an interaction without increasing the number of components involved. 
How, then, should one choose the granularity at which to study a collective phenomenon? 
Our framework divides this question into three degrees of freedom. 
First, the initial mereology specifies what counts as a part---as illustrated by the distinction between subsets and partitions. 
Second, the level of refinement determines which relationships among these parts can be
expressed, such as joint requirements or alternative routes to an outcome. 
Third, the observable and its extension determine which properties of these
relationships are quantified. 
Together, these choices allow descriptions of higher-order interactions to be tailored to the scientific question under investigation.

Remarkably, enriching a mereology can simplify the description of a system by allowing collective patterns that previously required several interaction
terms to be expressed directly (Fig.~\ref{fig:birkhoff-example}). 
Our results provide a mathematical explanation for this phenomenon: while disjunctive refinement introduces all monotone alternatives among existing parts, the min-extension of a nonnegative monotone observable selects only those predicates obtained by thresholding the original measurements.
These predicates form a single nested chain, yielding a sparse, nonnegative decomposition that can be computed exactly by sorting the original measurements
(Theorem~\ref{thm:threshold}).

Our three applications illustrate different consequences of this result. 
In classical information theory, refinement reveals redundant and synergistic contributions that cancel in interaction information, while yielding sparser
descriptions of Boolean functions on average.
In antibody binding, refinement resolves an apparent three-way synergistic interaction into contributions accessible from any one mutation,
any pair, or only all three together.
In quantum systems, refining the partition lattice recovers a hierarchy of separability descriptions and illustrates how the choice of observable determines which structures can be distinguished. 
Remarkably, the conditions of Theorem~\ref{thm:threshold} can also serve as a diagnostic: testing whether the multi-entropy, a promising measure of multipartite entanglement~\cite{gadde2022new}, satisfies them led us to a counterexample to its conjectured monotonicity~\cite{gadde2024monotonicity}.

Several ingredients of this framework have precedents. The lattice of antichains underlying partial information decomposition (PID) was introduced by Williams and Beer~\cite{williams2010nonnegative}, and Gutknecht \textit{et al.}\ interpreted it in terms of parthood and formal logic~\cite{gutknecht2021bits}. 
Here, the antichain lattice appears as one instance of a general construction, which yields Szalay's separability
labels~\cite{szalay2015multipartite} when applied to partitions instead of subsets. 
The chain structure in Theorem~\ref{thm:threshold} is the lattice counterpart of a classical result in evidence theory: consonant belief functions, or necessity measures, have nested focal elements~\cite{shafer1976mathematical,grabisch2009belief}. Our contribution is to recognise that min-extensions on Birkhoff lifts are of exactly this type, which turns a structural fact into an algorithm that never constructs the refined lattice. For PID, existing general algorithms reached five sources~\cite{jansma2025fast}. Independently of this work, a layer-cake construction was recently applied to the MMI decomposition~\cite{van2026between}; our results extend it to every min-extension and every positive mixture of min-extensions (such as the measure $I_{\min}$ introduced in Ref.~\cite{williams2010nonnegative}) and to the partition lattice.

The approach has several limitations which are worth highlighting. First, the min-extension determines what the refined atoms mean; the term on an antichain measures how much information is guaranteed to be available from whichever of its coalitions one holds, not that the same information is available from each. This is the amount-versus-content criticism of decompositions of the mutual information via MMI and others~\cite{bertschinger2012shared,harder2013bivariate}, and applies to every min-extension. 

Second, extensions other than the minimum need not be non-negative, chain-supported, or efficiently computable, and Theorem~\ref{thm:threshold} does not apply to them. 
Third, the method in principle needs every original value---for the subset mereology of $n$ sources, it needs all $2^n-1$ coalition values, each of which must be measured or estimated. With finite data, small atoms can arise from estimation bias or from measurement noise near a threshold, so empirical decompositions need
null models before small atoms, or atoms at the top of the chain, are interpreted.

These results suggest several directions for future work. Extensions other than the minimum, such as mixtures indexed by components of the target, could make refined decompositions sensitive to the content as well as the amount of information. 
Iterated refinement raises a related question: repeating a disjunctive lift with the min-extension adds no new atoms, because a minimum over minima is again a minimum. One way to generate new structure at higher levels is through alternating conjunctive and disjunctive lifts with
matching max- and min-extensions, as in the partial-separability classes $C(D(\Pi(S)))$. 

Moreover, Möbius inversion applies to observables valued in any Abelian group~\cite{forre2025m}, such as vector-valued model outputs, for which there need not be a canonical notion of minimum; refining such observables will require extension rules
of a different kind.
Finally, a broader question is whether suitable mereologies can themselves be inferred from data. The construction developed here generates families of candidate descriptions, which could be compared according to the sparsity, stability and interpretability of their interaction decompositions.

In conclusion, what makes an interaction higher-order depends on what we recognise as a part and on the relationships we allow between them. 
Making these choices explicit allows us to investigate how our understanding of collective phenomena changes under alternative descriptions, and to ask which descriptions reveal their organisation most clearly. 
Mereological refinement provides a systematic way to explore these possibilities, allowing researchers to adapt the language of higher-order interactions to the forms of collective organisation they seek to understand.

\section*{Data and Code Availability} Code to download the data and reproduce the analyses and figures is available at \cite{repro_notebook}.

\bibliography{refs}

\appendix

\section{Derivatives on mereologies}
\label{app:mereology_examples}

Let $\cP$ be a mereology (a locally finite partially ordered set), and $f, g: \cP \to \R$. The Möbius inversion theorem then states that
\begin{align}
    f(x) = \sum_{y\leq x} g(y) \iff g(x)=\sum_{y\leq x} \mu_\cP(y,x)f(y) ~, \label{eq:MIT}
\end{align}
where $\mu_\cP$ is the Möbius function of $\cP$, a combinatorial/topological object that counts chains on $\cP$ \cite{rota1964mobius,stanley2011enumerative,Hall1936}. We call $g$ the \emph{Möbius inversion} of $f$.

On a totally ordered \emph{chain} mereology $\cP = \{x_1\leq x_2\leq \ldots \leq x_n\}$, the Möbius inversion $g$ of a function $f$ is simply $g(x_i) = f(x_i) - f(x_{i-1})$. This amounts to the discrete derivative of $f$ so we also write $g = \partial f$. 

The discrete mereology $\cN$ is a set with only the equality relation, which makes Möbius inversion trivial, since then $f=\partial f$ for any $f:\cN \to \R$. 
On a general mereology $\cP$, $\partial f$ is a more complicated function, that depends on the structure of $\cP$ through its Möbius function $\mu_\cP$.

Given any mereology, $\partial v(x)$ describes the incremental change in $v$ as the part $x$ is constructed from smaller parts. It is the `derivative' of $v$ as parts `come together', properly correcting for any double counting resulting from the nested parthood structure. On the subset mereology $\cB_N$, the Möbius function is given by $\mu(y, x) = (-1)^{|x|-|y|}$ and this overcounting correction is implemented by the famous inclusion-exclusion principle. On some mereologies $\mu$ can be hard to calculate, but when a mereology $\mathcal{Q}$ arises as a Birkhoff lift of $\cP$, then a closed-form expression for $\mu_{\mathcal{Q}}$ exists.

With this construction, many well-known notions of (higher-order) interaction can be identified with the \emph{unique} Möbius inverse of some natural observable. A table of examples is shown in Table~\ref{tab:encyclomobius}. 


\begin{table*}[ht]
\centering
\small
\begin{tabular}{@{}llll@{}}
\toprule
\textbf{Field of Study} & \textbf{Observable} & \textbf{Mereology} & \textbf{Möbius inversion} \\
\midrule
{\textbf{Statistics}}
  & Moments                & $\Pi(S)$              & Cumulants \cite{speed1983cumulants} \\
  & Free moments           & Non-crossing $\Pi(S)$ & Free cumulants \cite{speicher1994multiplicative} \\
  & Causal effects         & $D(\cB_N)$              & Causal synergy/redundancy \cite{jansma2026decomposing}\\
\midrule
{\textbf{Information Theory}}
  & Entropy            & $\cB_N$   & Mutual information \cite{bell2003coinformation}\\
  & Entropy            & Chinese lantern & Total correlation \cite{jansma2023higher}\\
  & Redundant information & $D(\cB_N)$ & Synergy/redundancy atom (PID)\cite{williams2010nonnegative}\\
  & Double redundancy & $D(\cB_N) \times D(\cB_N) $ & $\Phi$ID atoms \cite{mediano2021towards}\\
\midrule
{\textbf{Biology}}
  & Pheno-genotype map      & $\cB_N$ & Epistasis \cite{beerenwinkel2007epistasis}\\
  & Gene expression profile & $\cB_N$ & Genetic interactions \cite{jansma2023higher_diss,jansma2025high}\\
\midrule
{\textbf{Physics}}
  & Configuration energy                  & $\cB_N$   & Ising interactions \cite{jansma2023higher}\\
  & Correlation functions   & $\Pi(S)$ & Ursell functions \cite{ursell1927evaluation}\\
  & Quantum corr.\ functions & $\Pi(S)$ & Scattering amplitudes \\
\midrule
{\textbf{Game Theory}}
  & Coalition value & $\cB_N$  & Harsanyi dividends \cite{harsanyi1959bargaining}\\
  & Shapley value   & $\cB_N^*$ & Normalised coalition synergy \cite{harsanyi1963simplified}\\
\midrule
{\textbf{Climate science}}
  & Model response & $\cB_N$  & Stein-Alpert factors \cite{jansma2026climate}\\
\midrule
{\textbf{Artificial Intelligence}}
  & Output probabilities & $\cB_N$ & Feature interaction \\
  & Dempster--Shafer belief        & Lattices & Evidence weight \cite{shafer1976mathematical}\\
  & Latent representation & Lexical spans & Semantic synergy \cite{jansma2026compositional}\\
\bottomrule
\end{tabular}
\caption{A selection of quantities that were independently developed across fields, that all correspond to Möbius inversions on particular mereologies. Table is based on \cite{jansma2024mereological} and extended with new references. }
\label{tab:encyclomobius}
\end{table*}

\section{Categorical interpretation of Birkhoff lifts}
\label{app:categorical}

Let us provide a bit of context regarding the categorical perspective on the Birkhoff lift, as described in Sec.~\ref{sec:categorical}. More information can be found in Refs.~\cite{spivak2014category,rosiak2022sheaf,leinster2014basic}.

Let $\mathbf{Bool}$ denote the two-element poset
$\{0\leq1\}$ regarded as a category. Since functors between
posets are precisely monotone maps, the objects of the
functor category $[P,\mathbf{Bool}]$ are monotone
Boolean-valued functions. Moreover, since $\mathbf{Bool}$
is a thin category, a natural transformation
$F\Rightarrow G$ exists if and only if
\begin{equation}
    F(x)\leq G(x)
    \qquad\text{for all }x\in P.
\end{equation}
Naturality follows automatically from thinness.
Consequently, $[P,\mathbf{Bool}]$ is itself a poset,
equipped with the pointwise ordering.

\begin{proposition}[Categorical characterisation]\label{prop:catchar}
Let $[P,\mathbf{Bool}]_{\neq 0}$ denote the full
subcategory obtained by excluding the identically
false predicate. Then
\begin{align}
    C(P)&\cong[P^*,\mathbf{Bool}]_{\neq 0},\\
    D(P)&\cong[P,\mathbf{Bool}]_{\neq 0}^*.
\end{align}
\end{proposition}

\begin{proof}
Every monotone Boolean function $F:P\to\mathbf{Bool}$
is uniquely determined by its truth set
\begin{equation}
    U_F:=\{x\in P\mid F(x)=1\},
\end{equation}
which is an up-set of $P$. Conversely, the characteristic
function of every up-set is monotone. Moreover,
\begin{equation}
    F\leq G\iff U_F\subseteq U_G.
\end{equation}
Excluding the identically false predicate and reversing
the ordering yields $D(P)$. Applying the same argument
to $P^*$ yields $C(P)$.
\end{proof}

\paragraph{Yoneda embedding.}
Every part $x\in P$ determines two canonical predicates
\begin{align}
    h_x(y)&:=\mathbf{1}[y\leq x],\\
    h^x(y)&:=\mathbf{1}[x\leq y],
\end{align}
belonging to $[P^*,\mathbf{Bool}]$ and
$[P,\mathbf{Bool}]$, respectively. These are known
as \emph{representable} predicates.

The $\mathbf{Bool}$-enriched Yoneda lemma
\cite{rosiak2022sheaf} takes the particularly simple
form
\begin{align}
    h_x\leq F &\iff F(x)=1,\\
    h^x\leq G &\iff G(x)=1,
\end{align}
for $F:P^*\to\mathbf{Bool}$ and
$G:P\to\mathbf{Bool}$. Both equivalences follow
directly from monotonicity.

Taking $F$ and $G$ to be representable predicates
yields
\begin{equation}
    x\leq y
    \iff h_x\leq h_y
    \iff h^y\leq h^x.
\end{equation}
Hence the embeddings $\eta_C$ and $\eta_D$ in
Eqs.~(B5)--(B6) are instances of the Yoneda embedding
and its dual. In particular, the original mereology
is recovered as the full subcategory of representable
predicates within each lift.

Finally, every monotone Boolean predicate can be
expressed as a pointwise disjunction of representable
predicates:
\begin{align}
    F &= \bigvee_{x:F(x)=1}h_x,\\
    G &= \bigvee_{x:G(x)=1}h^x.
\end{align}
For nonzero predicates, these correspond respectively
to joins in $C(P)$ and meets in $D(P)$, establishing
the connection between the categorical and algebraic
descriptions of refinement.

\section{Refinement and min/max extensions}
\label{si:sec:birkhoff-extensions}

\subsection{Birkhoff lifts and domain extensions}
\label{si:sec:min-extension}
Let $\cP$ be a mereology, $\cP^*$ its order-reversed dual, and let $J(\cP)$ denote the set of down-sets in $\cP$, ordered by inclusion. We define the conjunctive and disjunctive Birkhoff lifts as the partially ordered sets

\begin{align}
    C(\cP) &= \{\max (U) \mid U\in J(\cP)\setminus \emptyset\}\\
    D(\cP) &= \{\max (U) \mid U\in J(\cP^*)^*\setminus \emptyset\}
\end{align}
That is, the conjunctive lift consists of the nonempty down-sets of $\cP$, ordered by inclusion, and the disjunctive lift of the nonemtpy up-sets, ordered by reverse inclusion. We take the maximal elements of the down-sets so that the elements of the Birkhoff lifts are individual antichains of $\cP$. 

\begin{definition}[Min-extension]
  \label{si:def:min-extension}
  Given a function \(f:\cP\to\R\) , its min-extension is the function $\tilde f: D(\cP) \to \R$ given by
  \begin{equation}
    \tilde f(u):=\min_{x\in u}f(x).
    \label{si:eq:min-extension}
  \end{equation}
\end{definition}

\begin{theorem}[Threshold-chain formula]
  \label{si:thm:threshold-chain}
  Let \(\cP\) be a finite mereology and let
  \(f:\cP\to\R\) be monotone on $\cP$.  Let
  \begin{equation}
    t_1<\cdots<t_r
    \label{si:eq:positive-levels}
  \end{equation}
  be the distinct values attained by \(f\), set $t_0=0$, and define the superlevel up-sets by
  \begin{equation}
    U_k:=\{x\in P:f(x)\geq t_k\},
    \qquad k=1,\ldots,r.
    \label{si:eq:threshold-upsets}
  \end{equation}
  Let $u_k := \min U_k$ denote the antichain in $\cP$ that defines the up-set. 
  Then the M\"obius transform of the min-extension in
  \cref{si:def:min-extension} on $D(\cP)$, is
  \begin{equation}
    \partial \tilde f
    =
    \sum_{k=1}^{r}(t_k-t_{k-1})\,\delta_{u_k}.
    \label{si:eq:threshold-spectrum}
  \end{equation}
  This implies that 
  \begin{align}
      \partial \tilde f\geq0 \iff \min f\geq 0, 
  \end{align}
  that is, $\tilde f$'s Möbius inversion is nonnegative on all elements except possibly on the bottom element of $D(\cP)$ and its support lies on the chain
  \begin{equation}
    u_1\leq u_2\leq\cdots\leq u_r
    \qquad\text{in } D(\cP).
    \label{si:eq:threshold-chain}
  \end{equation}
  Hence \(\ \tilde f\) has at most \(r\leq |\cP|\) nonzero M\"obius coefficients.
\end{theorem}

\begin{proof}
  Monotonicity of \(f\) implies that every \(U_k\) is an up-set.  Because the \(t_k\) are distinct attained values,
  \(U_1\supsetneq U_2\supsetneq\cdots\supsetneq U_r\).  Reverse inclusion therefore gives the chain in \cref{si:eq:threshold-chain}.

  The finite layer-cake identity states that for every \(c\) in the range of
  \(f\),
  \begin{equation}
    c
    =
    \sum_{k=1}^{r}(t_k-t_{k-1})\1[c\geq t_k].
    \label{si:eq:finite-layer-cake}
  \end{equation}
  Applying \cref{si:eq:finite-layer-cake} to
  \(c=\tilde f (u)=\min_{x\in u}f(x)\) gives
  \begin{align}
    \tilde f(u)
    &=
    \sum_{k=1}^{r}(t_k-t_{k-1})
      \1\!\left[\min_{x\in u}f(x)\geq t_k\right]
    \notag\\
    &=
    \sum_{k=1}^{r}(t_k-t_{k-1})
      \1[\uparrow u\subseteq \uparrow u_k]
    \notag\\
    &=
    \sum_{k=1}^{r}(t_k-t_{k-1})
      \1[u_k\leq u].
    \label{si:eq:min-layer-cake}
  \end{align}
  For fixed \(w\in D(\cP)\), define its lower-unanimity function
  \begin{align}
    h_w(u):&=\1[w\leq u] \label{si:eq:lower-unanimity}\\
    &= \sum_{v\leq u}\delta_w(v),
  \end{align}
  so the M\"obius inverse of \(h_w\) is exactly \(\delta_w\).  Equation \eqref{si:eq:min-layer-cake} is a linear combination of the functions \(h_{u_k}\).  Linearity of M\"obius inversion therefore yields \cref{si:eq:threshold-spectrum}; signs and support follow immediately.
\end{proof}

\subsection{Positive mixtures of min-extensions}
\label{si:sec:positive-mixtures}

Linearity of Möbius inversion leads to a similar theorem for positive mixtures of min-extensions.

\begin{theorem}[Positive mixtures of threshold decompositions]
  \label{si:thm:positive-mixtures}
  For \(j=1,\ldots,m\), let \(f_j:\cP\to\R\) be nonnegative monotone and let
  \begin{equation}
    \tilde f_j(u):=\min_{x\in u}f_j(x),
    \qquad u\in D(\cP).
    \label{si:eq:component-min-extensions}
  \end{equation}
  Let \(w_j\geq0\) and define \(g:=\sum_{j=1}^m w_j\tilde f_j\).  Write \(t^j_{1}<\cdots<t^j_{r_j}\) for the distinct positive levels of \(\tilde f_j\), and define the superlevel sets
  \begin{equation}
    U^j_{k}:=\{x\in P:\tilde f_j(x)\geq t^j_{k}\},
    \label{si:eq:mixture-threshold-upsets}
  \end{equation}
  labeled by their set of minimal elements $u^j_k = \min U^j_k$. 
  Then,
  \begin{equation}
    \partial g
    =\sum_{j=1}^m\sum_{k=1}^{r_j}
      w_j(t^j_{k}-t^j_{k-1})\,\delta_{u^j_{k}}.
    \label{si:eq:positive-mixture-spectrum}
  \end{equation}
  Hence every coefficient is nonnegative and the support is the union of the \(m\) chains in the mixture.  Note that this union of chains need not be a chain itself. 
\end{theorem}

\begin{proof}
  Theorem~\ref{si:thm:threshold-chain} gives
  \(\partial \tilde  f_j=\sum_k(t^j_{k}-t^j_{k-1})\delta_{u^j_{k}}\) for every \(j\).
  Linearity of M\"obius inversion yields
  \(\partial g=\sum_jw_j\partial \tilde f_j\), which is exactly Eq.~\eqref{si:eq:positive-mixture-spectrum}.
\end{proof}

The nonnegativity assumption on the weights is essential only for the sign
conclusion.  Formula~\eqref{si:eq:positive-mixture-spectrum} remains valid for
arbitrary real weights, but cancellations and negative coefficients can then
occur.

\subsection{Max-extension duality}
\label{app:max-extension}
\begin{definition}[Max-extension]
  \label{si:def:max-extension}
  Given a function \(f:\cP\to\R\), its max-extension is the function
  \(\hat f: C(\cP)\to\R\) given by
  \begin{equation}
    \hat f(d):=\max_{x\in d}f(x).
    \label{si:eq:max-extension}
  \end{equation}
\end{definition}

\begin{theorem}[Dual threshold-chain formula]
  \label{si:thm:dual-threshold-chain}
  Let \(\cP\) be a finite mereology and let \(f:\cP\to\R\) be monotone
  on \(\cP\). Let
  \begin{equation}
    t_1<\cdots<t_r
    \label{si:eq:dual-levels}
  \end{equation}
  be the distinct values attained by \(f\), set \(t_{r+1}=0\), and define
  the sublevel down-sets by
  \begin{equation}
    L_k:=\{x\in\cP:f(x)\leq t_k\},
    \qquad k=1,\ldots,r.
    \label{si:eq:threshold-downsets}
  \end{equation}
  Let \(d_k:=\max L_k\) denote the antichain in \(\cP\) that defines the
  down-set. Then the upper M\"obius transform of the max-extension in
  \cref{si:def:max-extension} on \(C(\cP)\), defined by
  \(\hat f(d)=\sum_{e\geq d}\partial^{\uparrow}\hat f(e)\), is
  \begin{equation}
    \partial^{\uparrow}\hat f
    =
    \sum_{k=1}^{r}(t_k-t_{k+1})\,\delta_{d_k}.
    \label{si:eq:dual-threshold-spectrum}
  \end{equation}
  This immediately shows that
  \begin{align}
    \partial^{\uparrow}\hat f\leq0 \iff \max f\leq 0,
  \end{align}
  that is, \(\hat f\)'s upper M\"obius inversion is nonpositive on all
  elements except possibly on the top element of \(C(\cP)\), and its
  support lies on the chain
  \begin{equation}
    d_1\leq d_2\leq\cdots\leq d_r
    \qquad\text{in } C(\cP).
    \label{si:eq:dual-threshold-chain}
  \end{equation}
  Hence \(\hat f\) has at most \(r\leq|\cP|\) nonzero upper M\"obius
  coefficients.
\end{theorem}

\begin{proof}
  Dual to the proof of Theorem \ref{si:thm:threshold-chain}.
\end{proof}

Although \cref{si:thm:dual-threshold-chain} is the exact dual of
\cref{si:thm:threshold-chain} (it is that theorem applied to
\((\cP^{*},-f)\), since
\(D(\cP^{*})=C(\cP)^{*}\), it plays a different role.
Our decompositions use the lower M\"obius transform to capture the notion of parthood, under which the max-extension is neither chain-supported nor sign-definite. 
\section{Information-theory derivations}
\label{si:information-derivations}

\subsection{The PID order as a Birkhoff refinement}
\label{si:pid-order}
An element of the Williams--Beer redundancy lattice is a nonempty antichain $\alpha\subseteq \cB_N$. To make the connection to the PID literature explicit, we follow their notation and write antichains with Greek letters and sets in uppercase. This PID lattice is ordered by
\begin{align}
  \alpha&\preceq_{\mathrm{WB}}\beta\\
  \quad&\Updownarrow\quad\\
  &\text{for every $B\in\beta$ there is an $A\in\alpha$ with $A\subseteq B$}.
  \label{si:eq:wb-order}
\end{align}
Note that 
\begin{equation}
  \mathord{\uparrow}\alpha
  =\{C\in B_N:\text{there is an $A\in\alpha$ with $A\subseteq C$}\}.
  \label{si:eq:generated-upset}
\end{equation}
Then in the language of Birkhoff lifts, the ordering $\preceq_{\mathrm{WB}}$ becomes
\begin{equation}
  \alpha\preceq_{\mathrm{WB}}\beta
  \quad\Longleftrightarrow\quad
  \mathord{\uparrow}\alpha\supseteq\mathord{\uparrow}\beta.
  \label{si:eq:pid-order-equivalence}
\end{equation}
The Williams--Beer redundancy lattice is thus order-isomorphic
to the disjunctive Birkhoff lift $D(\cB_N)=D(C(\cN))$ ordered by reverse inclusion
\cite{williams2010nonnegative}.  Excluding the empty source coalition and the empty up-set gives the usual PID convention (adjoining them adds only boundary elements and leaves the interior order unchanged).

Under this identification, an antichain records the minimal source coalitions that make an item of information available.  For example, $\{\{1,2\}\}$ represents availability only from the joint source, whereas $\{\{1\},\{2\}\}$ represents availability from either source.  These are different elements of the refined order even though the subset lattice has no separate coordinates for them.

\subsection{MMI as a min-extension}
\label{si:mmi-arbitrary-sources}
For $A\in \cB_N$, set $f(A)=I(X_A;Y)$. Mutual information is nonnegative and
monotone under inclusion. Consequently,
\begin{equation}
 I^{\mathrm{MMI}}(\alpha)
 =\min_{A\in\alpha}f(A)=\min_{A\in\uparrow\alpha}f(A),
 \label{si:eq:mmi-upset}
\end{equation}
is precisely the min-extension on $D(\cB_N)$ \citep{barrett2015exploration}.
Theorem~\ref{si:thm:threshold-chain} gives the complete spectrum: if
$0<v_1<\cdots<v_r$ are the distinct positive values of $f$, with baseline $v_0=0$,
then $U_k=\{A:f(A)\geq v_k\}$ has mass $v_k-v_{k-1}$ and all
other atoms vanish:
\begin{equation}
 \partial I^{\mathrm{MMI}}=\sum_{k=1}^r(v_k-v_{k-1})\delta_{u_k}.
 \label{si:eq:mmi-threshold-spectrum}
\end{equation}
There are at most $2^n-1$ positive atoms.

\subsection{The Williams--Beer min-extension \texorpdfstring{$I_{\min}$}{I-min}}
\label{si:imin-outcome-wise}

The Williams--Beer redundancy measure $I_{\min}$ is related to, but distinct from, MMI.  For a set of input variables $X$ and supported outcome $y$, the specific information is a function $I_{\mathrm{spec}}(~.~;y): \cB_X \to \R$, defined as
\begin{equation}
  I_{\mathrm{spec}}(A;y)
  =D\!\left(p_{A\mid y}\,\middle\|\,p_{A}\right).
  \label{si:eq:specific-information}
\end{equation}
If $A\subseteq B$, the data-processing
inequality for relative entropy gives
\begin{equation}
  I_{\mathrm{spec}}(A;y)
  \leq I_{\mathrm{spec}}(B;y).
  \label{si:eq:specific-information-monotonicity}
\end{equation}
For each fixed $y$, the threshold-chain theorem consequently applies to the monotone function $I_{\mathrm{spec}}(~.~;y)$.

The original redundancy measure $I_{\min}$ averages the specific information, so is an example of the positive mixtures in Section \ref{si:sec:positive-mixtures}:
\begin{equation}
  I_{\min}(\alpha)
  =\sum_y p(y)\min_{A\in\alpha}I_{\mathrm{spec}}(X_A;y).
  \label{si:eq:imin-definition}
\end{equation}

By Theorem \ref{si:thm:positive-mixtures}, $\partial I_{\min}: D(\cB_X) \to \R$ is thus nonnegative and supported on a union of chains:
\begin{align}
    \partial I_{\min} = \sum_y p(y) \partial I_{\mathrm{spec}}
\end{align}

\section{Quantum entanglement hierarchies}
\label{app:quantum}

\subsection{Closed forms for GHZ$_5$ and W$_5$}
\label{app:ghzw5}
Let $\beta_k\in D(\Pi(S))$ be the antichain of all partitions into exactly $k$ blocks, and $\gamma_k$ the antichain of minimal partitions whose blocks have at most $k$ elements. Their up-sets are Szalay's $k$-separability and $k$-producibility labels~\cite[Eq.~(41)]{szalay2015multipartite}, and $\beta_2=u_b$. For five qubits, $\gamma_3$ consists of the $3|2$ cuts and $\gamma_2$ of the $2|2|1$ partitions.

For GHZ$_n$ every proper block has entropy 1~bit, so $C_\psi(\pi)=|\pi|$, and
Theorem~\ref{thm:threshold} gives
\begin{equation}
  \partial C^{\min}_{\mathrm{GHZ}_5}
  = 2\,\delta_{\beta_2}+\delta_{\beta_3}+\delta_{\beta_4}+\delta_{\beta_5}.
  \label{eq:ghz5}
\end{equation}
For W$_n$ a block of $m$ qubits has entropy $h(m/n)$, with $h$ the binary
entropy. With $h_1=h(1/5)\approx0.722$ and $h_2=h(2/5)\approx0.971$~bits, so
that $h_1<h_2<2h_1$,
\begin{equation}
  \begin{aligned}
    \partial C^{\min}_{\mathrm{W}_5}
    ={}& 2h_1\,\delta_{\beta_2} + 2(h_2-h_1)\,\delta_{\gamma_3}\\
     & + (2h_1-h_2)\,\delta_{\beta_3} + (h_2-h_1)\,\delta_{\gamma_2}\\
     & + (2h_1-h_2)\,\big(\delta_{\beta_4}+\delta_{\beta_5}\big).
  \end{aligned}
  \label{eq:w5}
\end{equation}
The producibility labels are nonzero only for W$_5$, in proportion to
$h_2-h_1$: its balanced cuts carry more correlation than unbalanced ones,
whereas for GHZ$_5$ only the number of blocks matters.

\subsection{A counterexample to the monotonicity of multi-party entanglement conjecture\label{app:monotonicity_conjecture}}

Consider the four-qubit state on $A{:}B{:}C{:}D$:
\begin{align}
  |\psi\rangle=\tfrac19\big(&7|0000\rangle+4|1100\rangle+2|0101\rangle\nonumber\\
  &+2|0110\rangle+2|1001\rangle-2|1010\rangle\big),
  \label{eq:counterex}
\end{align}

The multi entropy of this state grows when parties $C$ and $D$ are merged: $S_3^{(4)}(A{:}B{:}C{:}D)<S_3^{(3)}(A{:}B{:}CD)$. This violates the conjecture in \cite{gadde2024monotonicity}. Calculation included in the reproducibility notebook \cite{repro_notebook}. After this example came up, we found a family of states that violate the conjecture at all $q\geq 4$ and all $n\geq 3$, a proof of which is forthcoming \cite{jansma2026monotonicity}.

\label{SI/si:boolean-experiments}
\section{Boolean-function experiments}
\label{si:sec:boolean-census}
For each Boolean map $f:\{0,1\}^n\to\{0,1\}$, let $Y=f(X_1,\ldots,X_n)$,
with independent fair inputs, and evaluate the coalition profile
\begin{equation}
 v_f(T)=I(Y;X_T)=H(Y)-H(Y\mid X_T),
 \label{si:eq:boolean-valuation}
\end{equation}
using base-two logarithms. Let $\partial v_f$ and $\partial^\uparrow v_f$ be its M\"obius
inversions on $\cB_N$ and $\cB_N^*$, respectively. The coarse support count is
\[
 s^{\mathrm{coarse}}(f)=\min\{|\text{supp} (\partial v_f)|,|\text{supp} (\partial^\uparrow v_f)|\}.
\]
The refined count $s^{\mathrm{MMI}}(f)$ is the number of distinct positive information levels. This computes the MMI spectrum without enumerating the ambient PID lattice. We compare numbers of active coefficients.

We enumerate all $16$, $256$, and $65,536$ truth tables for $n=2,3,4$. For $n=5,6$, we sample $400,000$ truth tables independently and uniformly with replacement. The sampled calculations count coefficients with absolute value greater than $10^{-12}$ bits. Standard errors in Table~\ref{si:tab:boolean-summary} are sample standard deviations divided by $\sqrt{400,000}$.

\begin{table}[ht]
\centering
\caption{Mean active coefficients. Parentheses give Monte Carlo standard
errors; dashes indicate complete enumerations.}
\label{si:tab:boolean-summary}
\begin{tabular}{@{}rrll@{}}
\toprule
$n$ & Functions & Subset mean (SE) & MMI mean (SE)\\
\midrule
2 & 16 & 1.875 (---) & 1.375 (---)\\
3 & 256 & 5.398 (---) & 3.211 (---)\\
4 & 65,536 & 13.222 (---) & 6.982 (---)\\
5 & 400,000 & 29.457 (0.0038) & 15.648 (0.0044)\\
6 & 400,000 & 61.775 (0.0032) & 37.316 (0.0077)\\
\bottomrule
\end{tabular}
\end{table}

Code reproducing the calculations and figure is available in the accompanying repository \citep{repro_notebook}.

\section{Analysis of \citet{phillips2021binding} data}\label{app:biomethods}
We downloaded the \citet{phillips2021binding} data on the H3 binding affinity of the CR9114 antibody, made available through \url{https://github.com/klawrence26/bnab-landscapes/blob/main/Figures/Figure1/20210430_fdl_9114.csv}. The data contains equilibrium dissociation constants $-\log_{10} K_d$ for each of $2^{16}$ mutational variants. For H3, $-\log_{10} K_d$ values below 6 fell outside the measurable range and were clamped to 6, so we treat all values below 6 as not binding, and those larger or equal than $6+\epsilon$ as binding, where we validated that the results are insensitive to $\epsilon$ in the range $[10^{-3}, 0.6]$. 

We calculate the decomposition both on each replicate separately, and on a pooled data set. Within a replicate, we treat binding as a binary outcome variable $Y$, and calculate the mutual information $I$ as
\begin{align}
    I(X;Y) = H(X) + H(Y) - H(X,Y)
    \intertext{where}
    H(Z) = -\sum_{z} p(Z=z) \log_2 p(Z=z)
\end{align}
As we have a single affinity value for each variant $X=x$, $H(X) = 16$ bits (except for replicate c, in which 296 affinity measurements are missing from the data; for replicate c we therefore impose a renormalised uniform distribution). 

To calculate the information that the mutations carry about the pooled binding, we let $p(Y|x)$ denote the fraction of replicates in which variant $x$ binds, and calculate the mutual information as above. 

Code to download the data, reproduce the the mutual information and Möbius inversion calculation, and figure generation, is available from \citep{repro_notebook}.

\end{document}